\documentclass[journal=jctcce,manuscript=article]{achemso}
\usepackage{amsmath,amssymb,graphicx,booktabs,longtable,array,calc}
\usepackage[T1]{fontenc}
\usepackage[utf8]{inputenc}
\usepackage{newunicodechar}
\usepackage{xurl}
\newunicodechar{°}{\ensuremath{^\circ}}
\newunicodechar{Å}{\ifmmode\text{\AA}\else\AA\fi}
\newunicodechar{×}{\ensuremath{\times}}
\newunicodechar{Δ}{\ensuremath{\Delta}}
\newunicodechar{Σ}{\ensuremath{\Sigma}}
\newunicodechar{Ψ}{\ensuremath{\Psi}}
\newunicodechar{α}{\ensuremath{\alpha}}
\newunicodechar{β}{\ensuremath{\beta}}
\newunicodechar{γ}{\ensuremath{\gamma}}
\newunicodechar{ε}{\ensuremath{\epsilon}}
\newunicodechar{η}{\ensuremath{\eta}}
\newunicodechar{θ}{\ensuremath{\theta}}
\newunicodechar{λ}{\ensuremath{\lambda}}
\newunicodechar{π}{\ensuremath{\pi}}
\newunicodechar{σ}{\ensuremath{\sigma}}
\newunicodechar{χ}{\ensuremath{\chi}}
\newunicodechar{ψ}{\ensuremath{\psi}}
\newunicodechar{ω}{\ensuremath{\omega}}
\newunicodechar{Ẽ}{\ensuremath{\tilde{E}}}
\newunicodechar{→}{\ensuremath{\rightarrow}}
\newunicodechar{−}{\ensuremath{-}}
\newunicodechar{≠}{\ensuremath{\ne}}
\newunicodechar{≥}{\ensuremath{\ge}}
\newunicodechar{□}{\ensuremath{\square}}
\newunicodechar{ℰ}{\ensuremath{\mathcal{E}}}
\newunicodechar{∠}{\ensuremath{\angle}}
\newunicodechar{≪}{\ensuremath{\ll}}
\newunicodechar{≫}{\ensuremath{\gg}}
\newunicodechar{⊆}{\ensuremath{\subseteq}}
\newunicodechar{⊥}{\ensuremath{\perp}}
\newunicodechar{⟨}{\ensuremath{\langle}}
\newunicodechar{⟩}{\ensuremath{\rangle}}

\setkeys{acs}{articletitle=true}
\author{Doyeol (David) Ahn}
\altaffiliation{Alternative e-mail: daveahn@ymail.com}
\email{dahn@uos.ac.kr}
\affiliation[University of Seoul]{Department of Electrical and Computer Engineering, University of Seoul, Seoul 02504, Republic of Korea}
\alsoaffiliation[Singularity Quantum]{Singularity Quantum Inc., Newport Beach, California 92660, United States}
\title{Reaction-center orbitals for the active space in ozone-based HfO\textsubscript{2} atomic layer deposition, and a test in sample-based quantum diagonalization}
\abbreviations{ALD, SQD, SKQD, AVAS, CASCI, NEVPT2, NOON}
\begin{document}
\begin{tocentry}
\includegraphics[width=3.25in,height=1.75in,keepaspectratio]{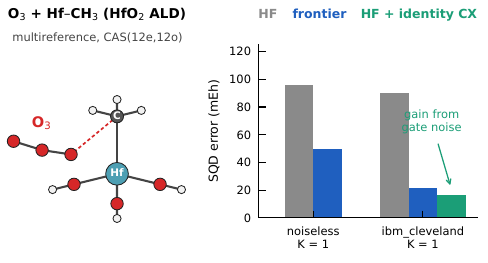}
\end{tocentry}
\begin{abstract}
Surface reactions in atomic layer deposition (ALD) can have strong static correlation, and a multireference treatment then needs an active space. That space is usually built from the highest occupied and lowest unoccupied molecular orbitals of the whole system. In a surface cluster these global frontier orbitals need not lie at the reaction center. We examine what this costs in two model reactions of HfO\textsubscript{2} ALD. The reaction of ozone with a Hf--CH\textsubscript{3} group is multireference at the reaction center, with frontier natural occupations of 1.80/0.20 during the approach, close to those of isolated ozone. In a CASCI(10e,10o) comparison of the same size, reaction-center orbitals obtained by projection onto the valence atomic orbitals of the reacting atoms capture this diradical character, whereas canonical HOMO and LUMO orbitals miss it and give a non-monotonic energy profile. After NEVPT2 the two profiles differ by at most 6.5 kcal/mol, so the advantage lies in the description of static correlation inside the active space. The ligand exchange between HfCl\textsubscript{4} and Hf(OH)\textsubscript{4} is single-reference and shows no such effect. The choice of orbitals matters for any method that works within the active space. In sample-based quantum diagonalization a frontier initial state raises the ground-state overlap from 0.71--0.88 to 0.92--0.97 and lowers the noiseless error from 91--113 mEh to 28--63 mEh at Krylov dimension K = 1, but the gain is one of subspace size and is gone by K = 4. On ibm\_cleveland the gain over Hartree--Fock is reproduced by a control circuit with identity-equivalent two-qubit gates, so there it comes from gate noise, and hardware comparisons need such controls.
\end{abstract}
\section{Introduction}

Atomic layer deposition (ALD) of HfO\textsubscript{2} is a key process for high-k gate dielectrics \cite{George2010,Wilk2001}. The surface reactions of ALD are usually studied by density functional theory (DFT). DFT is reliable when the electronic ground state is well described by a single determinant. On the other hand, some reaction steps in ALD involve bond breaking, radical intermediates or ozone, and these steps may have strong static correlation. In such cases a multireference treatment is required.

Quantum computers are expected to help for strongly correlated electronic structure problems. Sample-based quantum diagonalization (SQD) \cite{RobledoMoreno2025} and its Krylov extension (SKQD) \cite{Yu2025} are two practical approaches for near-term devices. In these methods, a quantum computer is used only to sample electronic configurations. The Hamiltonian is then projected onto the sampled subspace and diagonalized on a classical computer. The accuracy depends on whether the sampled subspace contains the important configurations of the ground state. As a result, the choice of the active space and of the initial state is important.

In general, the active space is built around the highest occupied and lowest unoccupied molecular orbitals (HOMO and LUMO) of the whole system. This choice is natural from the frontier orbital theory of Fukui \cite{Fukui1952}. However, in a surface cluster model the global HOMO and LUMO are not always located at the reaction center. They can be located at the cluster boundary or at other surface sites. In this case a HOMO/LUMO-based active space describes a part of the system that does not take part in the reaction. The multireference character found in such an active space can be misleading.

In this work, the author proposes to select the active space and the SKQD initial state from the frontier orbitals of the reaction center. The reaction-center orbitals are obtained by projection onto the valence atomic orbitals of the reacting atoms \cite{Sayfutyarova2017}. Automated active-space selection has also been developed from orbital entanglement measures \cite{Stein2016} and from ranked-orbital approximations \cite{King2021}. These methods select orbitals by their correlation; here we select them by their location at the reaction center and use the same frontier window to define the initial state of the quantum sampling. We then use a frontier state, the ground state in the four frontier orbitals of this space, as the initial state of SKQD. The frontier-orbital theory of Fukui motivates this choice, but it does not guarantee that the frontier window gives a good SKQD initial state. The window choice is our design, and its benefit is a hypothesis that we test by a bound on the ground-state overlap (Appendix A and Ref. \cite{AhnDrug2026}), by noiseless simulation, against classical baselines and on quantum hardware with a noise control. The approach is applied to two ALD reactions. The first is the ligand exchange between HfCl\textsubscript{4} and a hydroxylated Hf site, which serves as a single-reference control. The second is the reaction of ozone with a Hf--CH\textsubscript{3} surface group, which is a model of the oxidation step in ozone-based ALD. For each reaction we examine (1) whether multireference character is present at the reaction center, (2) how the HOMO/LUMO-based and reaction-center active spaces differ, (3) when the frontier initial state improves the convergence of SKQD, and (4) whether a hardware improvement reflects the initial state or the device noise. All calculations in this work use public precursors and model clusters.

\section{Methods}

\subsection{Models and reaction paths}

Two molecular cluster models are used. The first model is the ligand exchange reaction

\begin{equation}
\text{Hf(OH)}_4 + \text{HfCl}_4 \rightarrow \text{(HO)}_3\text{Hf--O--HfCl}_3 + \text{HCl}
\tag{1}
\end{equation}

where Hf(OH)\textsubscript{4} represents a hydroxylated Hf site. The reaction coordinate is the distance between the transferring hydrogen and the accepting chlorine, d(H--Cl). We fix d(H--Cl) at 2.20, 1.90, 1.70, 1.55, 1.45 and 1.35 Å and optimize all other coordinates. The second model is the reaction of ozone with a methyl group on a Hf site,

\begin{equation}
\text{(HO)}_3\text{Hf--CH}_3 + \text{O}_3 \rightarrow \text{(HO)}_3\text{Hf--OCH}_3 + \text{O}_2
\tag{2}
\end{equation}

Equation (2) is the overall stoichiometric reaction. In this work we study only a model reaction coordinate for its first step, the approach of ozone and the transfer of a methyl hydrogen to the terminal ozone oxygen O\textsubscript{a}; the later steps that lead to OCH\textsubscript{3} and O\textsubscript{2} are not computed. A closed-shell PBE optimization of the reactant complex is barrierless in this model: the ozone decomposes and a methyl hydrogen moves to ozone. We therefore use a rigid-geometry scan in two segments. The starting structure is built from standard bond lengths (Hf--C 2.20 Å, C--H 1.10 Å, Hf--O 1.95 Å, O--H 0.97 Å, O--O 1.28 Å, ∠OOO = 117°). In the approach segment, ozone is translated as a rigid body along the C→O\textsubscript{a} direction, with d(O\textsubscript{a}--C) = 3.60, 3.20, 2.90, 2.60 and 2.30 Å. In the H-transfer segment, at d(O\textsubscript{a}--C) = 2.30 Å, one methyl hydrogen is moved on a straight line toward a point 0.98 Å from O\textsubscript{a}, with fractions λ = 0.2, 0.4, 0.6, 0.8 and 1.0 of this displacement. Along this segment d(C--H) increases from 1.10 to 1.51 Å, and d(O\textsubscript{a}--H) decreases from 1.82 to 0.98 Å. No other atom is relaxed. Therefore the energies along this path include strain and are not reaction barriers; they are used only to order the points. The ligand exchange geometries are optimized with the PBE functional \cite{Perdew1996} and the def2-SVP basis set \cite{Weigend2005}, with the def2 effective core potential for Hf \cite{Andrae1990}, and the same basis set and potential are used in all calculations. Density fitting is used for the Coulomb and exchange integrals. The constrained optimizations are carried out with geomeTRIC \cite{Wang2016} interfaced to PySCF \cite{Sun2020}. For the ozone system a second-order SCF solver is used because the DIIS iterations converge slowly.

\subsection{Multireference diagnostics}

At each geometry we apply four diagnostics. (1) We compare the restricted Kohn--Sham (RKS) solution with a broken-symmetry unrestricted (UKS) solution \cite{Noodleman1981}. The UKS calculation starts from a guess in which the HOMO and LUMO are rotated by π/4 in opposite directions for the α and β spins. (2) We compare restricted (RHF) and unrestricted (UHF) Hartree--Fock solutions, and test the UHF solution for internal and external stability. (3) We compute the natural orbital occupation numbers (NOONs) of the UHF density \cite{Pulay1988}. (4) We carry out a complete active space self-consistent field (CASSCF) calculation and an n-electron valence state perturbation theory (NEVPT2) correction \cite{Angeli2001}. From the CASSCF wave function we report the NOONs and the largest configuration weight c\textsubscript{0}\textsuperscript{2}. A closed-shell state gives NOONs close to 2 and 0 and c\textsubscript{0}\textsuperscript{2} close to 1. A singlet diradical gives a pair of NOONs close to 1.

\subsection{HOMO/LUMO-based and reaction-center active spaces}

Two active spaces are compared. The HOMO/LUMO-based active space consists of the five highest occupied and five lowest unoccupied canonical orbitals, CAS(10e,10o). The reaction-center active space is obtained by the atomic valence active space (AVAS) method \cite{Sayfutyarova2017}. In AVAS the occupied and virtual orbitals are projected onto a set of valence atomic orbitals, and the orbitals with large projection are kept. For the ligand exchange we use the H 1s and Cl 3p orbitals of the transferring H--Cl pair and the O 2p orbitals of the donor oxygen. For the ozone reaction we use the O 2p orbitals of the three ozone oxygens, the C 2p orbitals of the methyl carbon and the 1s orbital of the transferring hydrogen. AVAS then selects 16 orbitals with 24 electrons (15 orbitals with 22 electrons at λ = 1.0). This space is too large for the SKQD simulation, so we keep the six highest occupied and six lowest unoccupied AVAS orbitals, CAS(12e,12o) with 853,776 determinants (924 α strings × 924 β strings in the Sz = 0 sector, not spin-adapted configuration state functions), and solve it by CASCI. In order to locate the frontier orbitals, we also compute the Mulliken population \cite{Mulliken1955} of each canonical orbital, summed over chemical fragments.

\subsection{Frontier initial state and SKQD}

Let H be the active-space Hamiltonian and \textbar ψ\textsubscript{0}⟩ the initial state. The Krylov states are defined by

\begin{equation}
\lvert \psi_k \rangle = e^{-iHk\Delta t}\, \lvert \psi_0 \rangle, \qquad k = 0, 1, \ldots, K-1
\tag{3}
\end{equation}

with K = 8 and Δt = π/(E\textsubscript{max} − E\textsubscript{0}), where E\textsubscript{0} and E\textsubscript{max} are the lowest and highest eigenvalues of H. From each Krylov state we draw N\textsubscript{s} determinants with probability \textbar⟨D\textbar ψ\textsubscript{k}⟩\textbar\textsuperscript{2}. The α and β strings that appear in the samples are collected, and their direct product defines a spin-closed subspace. H is diagonalized in this subspace. This step is the Galerkin projection of the eigenvalue problem onto the sampled subspace: the residual (H − E)ψ is made orthogonal to every determinant of the subspace, which for a symmetric H is the Rayleigh--Ritz method. The same Galerkin structure underlies the sample-based Krylov linear solver of Ref. \cite{AhnPark2026} (Appendix A). This product space also contains determinants that were never measured. The sampling bounds of Appendix A count only the direct observation of a determinant, so they are sufficient conditions and not the sample complexity of the product closure. The total number of shots is M = KN\textsubscript{s}. Unless stated otherwise N\textsubscript{s} is fixed, so that M grows with K; Sec. 3.2 also compares different K at a fixed total M. SQD corresponds to K = 1, in which only the initial state is sampled. We compare two initial states. The first is the Hartree--Fock determinant. The second is the frontier state, defined as the ground state of H restricted to the four orbitals from HOMO−1 to LUMO+1 with all lower orbitals doubly occupied. Except for the hardware runs in Sec. 2.5, the time evolution is computed exactly on a classical computer, by a Lanczos propagator and, for the larger space of Sec. 3.4, by a Chebyshev propagator, and sampling is done from the exact probabilities. Therefore the results do not include hardware noise or Trotter error. For each setting we repeat the sampling with five random seeds and report the median error relative to the active-space full configuration interaction (FCI) energy.

In order to see how the effect of the initial state depends on the size of the Krylov space, we also vary K = 1, 2, 4 and 8 at all ten points of the ozone path. We use two shot budgets: a fixed number of shots per Krylov state, N\textsubscript{s} = 1000 (total M = 1000K), and a fixed total, M = 8000 (N\textsubscript{s} = 8000/K). For this comparison the sampling is repeated with 20 random seeds, and we report the median error with a 95\% bootstrap confidence interval of the median.

\subsection{Hardware experiments}

On hardware we test SQD (K = 1) for the ozone path. The frontier state is prepared in its seniority-zero (paired) approximation. In this approximation the four α qubits of the window are prepared in a superposition of the six pair configurations, and each α qubit is then copied to the corresponding β qubit by a CNOT gate (Fig. 4). The paired approximation keeps 95--99.5\% of the weight of the frontier state along the path, and its noiseless SQD errors agree with those of the exact frontier state within 1.6 mEh. The circuits use 24 qubits in the Jordan--Wigner mapping, with the α orbitals on qubits 0--11 and the β orbitals on qubits 12--23. After transpilation the frontier circuit contains 20 two-qubit gates, and the HF circuit contains none. Both circuits are run at all ten points on the 156-qubit IBM processor ibm\_cleveland with 10,000 shots each, using the Qiskit Runtime sampler. The circuits are transpiled with Qiskit 2.6.1 at optimization level 3 (transpiler seed 7) without dynamical decoupling or Pauli twirling, and run with qiskit-ibm-runtime 0.51.0. The native two-qubit gate is CZ. Each transpiled frontier circuit has 20 CZ gates and depth 58--68 on 24 physical qubits, and each HF circuit has depth 2. In the calibration retrieved on 7 November 2026, which may differ slightly from that of the run day, the median readout error of the 24 qubits is 0.43\% and the median CZ error of the device is 0.18\%. The jobs ran on 6 November 2026 (UTC) with the device calibration of that day, and the total quantum processing time is 57 s. As a noise control, the HF determinant followed by identity-equivalent CNOT pairs on the window qubits is run on 7 November 2026 (UTC) at all ten points with the same settings (Sec. 3.3), using a further 31 s. On 8 November 2026 (UTC) the second Krylov state for K = 2 is run at all ten points with 4000 shots per circuit, using a further 29 s (Sec. 3.5). The two end points of the path are also measured on the IonQ Forte trapped-ion processor with 2,000 shots per circuit, using the default error mitigation of the IonQ service. The identity control is run at the same two points on IonQ on 8 November 2026 (UTC) with the same settings. This service returns aggregated outcome probabilities rather than single-shot records. We use these probabilities, multiplied by the number of shots and rounded, as the sample counts. The bootstrap of Table 5 treats them as multinomial counts, which does not include the uncertainty of the mitigation itself, and raw unmitigated counts are not available for comparison. Bitstrings with wrong numbers of α or β electrons are corrected by configuration recovery \cite{RobledoMoreno2025} with three iterations, and we report the median over three recovery seeds.

\section{Results}

\subsection{HfCl\textsubscript{4} ligand exchange: a single-reference control}

The PBE energy rises monotonically along d(H--Cl) and becomes flat below 1.45 Å (Fig. 1). The hydrogen moves from O to Cl between 1.55 and 1.35 Å, where d(O--H) increases from 1.14 to 1.68 Å. There is no separate maximum, and the barrier is close to the reaction energy of 22.4 kcal/mol in this small model. In the product complex HCl is still hydrogen bonded to the Hf--O--Hf bridge (d(H--Cl) = 1.35 Å).

\begin{figure}[tbp]
\centering
\includegraphics[width=\columnwidth]{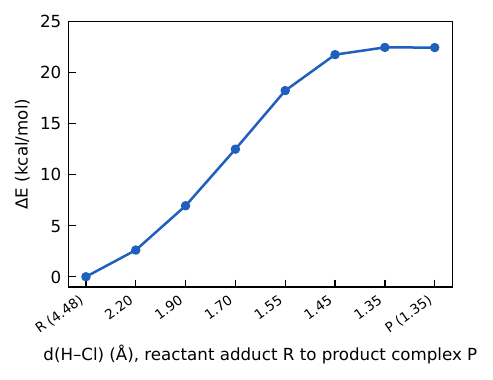}
\caption{Energy profile of Hf(OH)\textsubscript{4} + HfCl\textsubscript{4} → (HO)\textsubscript{3}Hf--O--HfCl\textsubscript{3} + HCl. PBE/def2-SVP, relative to the reactant adduct.}
\label{fig:1}
\end{figure}

All diagnostics indicate a closed-shell ground state along the path (Table 1). The broken-symmetry UKS and UHF calculations collapse to the restricted solutions, and the HF HOMO--LUMO gap stays above 4.6 eV. The CASSCF(10e,10o) NOONs of the frontier pair are 1.97--1.98 and 0.02, and c\textsubscript{0}\textsuperscript{2} is 0.96--0.97. This is expected because Hf(IV) is a d\textsuperscript{0} closed-shell ion and the proton transfer is heterolytic.

{\footnotesize\setlength{\tabcolsep}{2.2pt}\begin{longtable}[]{@{}lllllll@{}}
\caption{Diagnostics along the ligand exchange path. NOONs and c\textsubscript{0}\textsuperscript{2} are from CASSCF(10e,10o).}\tabularnewline
\toprule\noalign{}
Structure & d(H--Cl) (Å) & ΔE (kcal/mol) & PBE gap (eV) & E(UHF) − E(RHF) & Frontier NOONs & c\textsubscript{0}\textsuperscript{2} \\
\midrule\noalign{}
\endfirsthead
\toprule\noalign{}
Structure & d(H--Cl) (Å) & ΔE (kcal/mol) & PBE gap (eV) & E(UHF) − E(RHF) & Frontier NOONs & c\textsubscript{0}\textsuperscript{2} \\
\midrule\noalign{}
\endhead
\bottomrule\noalign{}
\endlastfoot
R (adduct) & 4.48 & 0.0 & 4.75 & 0 & 1.973 / 0.018 & 0.962 \\
S\textsubscript{1}.\textsubscript{55} & 1.55 & 18.2 & 4.60 & 0 & 1.972 / 0.019 & 0.961 \\
S\textsubscript{1}.\textsubscript{45} & 1.45 & 21.7 & 4.86 & 0 & 1.973 / 0.018 & 0.961 \\
P (complex) & 1.35 & 22.4 & 5.06 & 0 & 1.981 / 0.017 & 0.968 \\
\end{longtable}}

For this system SKQD converges smoothly from either initial state (Table 2). With 1000 shots per Krylov state the median error is 1.1--1.5 mEh, and with 5000 shots it is 0.2--0.5 mEh. The SQD error (K = 1) remains at 51--96 mEh because sampling from a single dominant determinant gives too few new configurations. The frontier state does not improve the convergence. Its overlap with the ground state, 0.966--0.975, is almost the same as that of the Hartree--Fock determinant, 0.961--0.968. Thus, for a single-reference reaction the frontier initial state gives neither an advantage nor a significant loss.

{\footnotesize\setlength{\tabcolsep}{2.2pt}\begin{longtable}[]{@{}llll@{}}
\caption{Median energy error (mEh) relative to CAS(10e,10o) FCI (dimension 63,504), five seeds, K = 8 for SKQD.}\tabularnewline
\toprule\noalign{}
\begin{tabular}[b]{@{}l@{}}Structure\end{tabular} & \begin{tabular}[b]{@{}l@{}}SQD, 1000\\shots: HF /\\frontier\end{tabular} & \begin{tabular}[b]{@{}l@{}}SKQD, 1000\\shots: HF /\\frontier\end{tabular} & \begin{tabular}[b]{@{}l@{}}SKQD, 5000\\shots: HF /\\frontier\end{tabular} \\
\midrule\noalign{}
\endfirsthead
\toprule\noalign{}
\begin{tabular}[b]{@{}l@{}}Structure\end{tabular} & \begin{tabular}[b]{@{}l@{}}SQD, 1000\\shots: HF /\\frontier\end{tabular} & \begin{tabular}[b]{@{}l@{}}SKQD, 1000\\shots: HF /\\frontier\end{tabular} & \begin{tabular}[b]{@{}l@{}}SKQD, 5000\\shots: HF /\\frontier\end{tabular} \\
\midrule\noalign{}
\endhead
\bottomrule\noalign{}
\endlastfoot
R (adduct) & 95.1 / 74.2 & 1.17 / 1.54 & 0.44 / 0.48 \\
S\textsubscript{1}.\textsubscript{55} & 95.7 / 81.4 & 1.12 / 1.35 & 0.22 / 0.28 \\
S\textsubscript{1}.\textsubscript{45} & 95.7 / 82.8 & 1.16 / 1.18 & 0.23 / 0.32 \\
P (complex) & 66.8 / 51.1 & 1.54 / 1.71 & 0.37 / 0.45 \\
\end{longtable}}

The reaction-center active space gives the same conclusion. AVAS with the H 1s, Cl 3p and donor O 2p orbitals selects 8 orbitals with 14 electrons at every point. In this space c\textsubscript{0}\textsuperscript{2} is 0.991--0.994, and the occupation of the H--Cl/O--H bonding natural orbital stays at 1.984--1.992 while its antibonding partner stays at 0.012--0.018. SKQD with 1000 shots per state reaches errors below 0.2 mEh from both initial states, because the space contains only 64 determinants. These results confirm that the ligand exchange is a single-reference reaction, and we use it as a control in the following.

\subsection{Ozone and the Hf--CH\textsubscript{3} group: multireference character at the reaction center}

Along the rigid path the CAS(12e,12o) energy rises by 34.0 kcal/mol over the approach segment and reaches 84.3 kcal/mol at λ = 1.0 (Table 3). Because no atom is relaxed, these values include strain and are not reaction barriers. We use them only to order the points.

In contrast to the ligand exchange, every diagnostic indicates a multireference ground state. The UHF solution lies 2.5--4.3 eV below RHF with ⟨S\textsuperscript{2}⟩ = 0.94--1.02, and the PBE HOMO--LUMO gap is only 0.3--0.7 eV. The ⟨S\textsuperscript{2}⟩ values show that the broken-symmetry UHF solution is spin contaminated, and they are not by themselves evidence of a singlet diradical. The singlet character is established by the CASCI natural occupations below, which are computed for the singlet state. In the reaction-center space the frontier natural orbitals have occupations 1.80 and 0.20, and c\textsubscript{0}\textsuperscript{2} is 0.88 over the whole approach segment. This is the diradical character of ozone itself \cite{Miliordos2014}: for isolated ozone at the same geometry and basis, CASSCF(12e,9o) gives frontier NOONs of 1.77/0.27 and c\textsubscript{0}\textsuperscript{2} = 0.82, and it is almost unchanged until d(O\textsubscript{a}--C) = 2.30 Å. During the H transfer the multireference character grows. The multireference character thus has two parts: an intrinsic part from ozone, present before the reaction, and a reaction-induced part that appears only during the H transfer (λ ≥ 0.6). At λ = 1.0 the occupations are 1.55 and 0.47 and c\textsubscript{0}\textsuperscript{2} falls to 0.71. At the same time the frontier orbitals change their location. At the start the HF HOMO is the Hf--C σ orbital (Mulliken population 0.70 on C and 0.19 on Hf) and the LUMO is the ozone π* orbital (0.99 on O\textsubscript{3}). At λ = 1.0 the HOMO has 0.60 of its population on O\textsubscript{3} and the LUMO has 0.48 on C. The frontier pair is then delocalized over the forming C--H--O unit.

{\footnotesize\setlength{\tabcolsep}{2.2pt}\begin{longtable}[]{@{}lllllll@{}}
\caption{Ozone path in the reaction-center space CAS(12e,12o) (FCI dimension 853,776). d = d(O\textsubscript{a}--C); λ = fraction of the H displacement at d = 2.30 Å. ΔE is the CASCI energy relative to the first point (rigid geometries, not a barrier). c\textsubscript{0}\textsuperscript{2} is also the overlap of the HF determinant with the ground state. Overlap, frontier = \textbar⟨ψ\textsubscript{0}\textbar Ψ⟩\textbar\textsuperscript{2} for the frontier state. SKQD errors in mEh, K = 8, median of five seeds.}\tabularnewline
\toprule\noalign{}
\begin{tabular}[b]{@{}l@{}}Point\end{tabular} & \begin{tabular}[b]{@{}l@{}}ΔE (kcal/mol)\end{tabular} & \begin{tabular}[b]{@{}l@{}}Frontier\\NOONs\end{tabular} & \begin{tabular}[b]{@{}l@{}}c\textsubscript{0}\textsuperscript{2}\end{tabular} & \begin{tabular}[b]{@{}l@{}}Overlap,\\frontier\end{tabular} & \begin{tabular}[b]{@{}l@{}}SKQD, 1000\\shots: HF /\\frontier\end{tabular} & \begin{tabular}[b]{@{}l@{}}SKQD, 5000\\shots: HF /\\frontier\end{tabular} \\
\midrule\noalign{}
\endfirsthead
\toprule\noalign{}
\begin{tabular}[b]{@{}l@{}}Point\end{tabular} & \begin{tabular}[b]{@{}l@{}}ΔE (kcal/mol)\end{tabular} & \begin{tabular}[b]{@{}l@{}}Frontier\\NOONs\end{tabular} & \begin{tabular}[b]{@{}l@{}}c\textsubscript{0}\textsuperscript{2}\end{tabular} & \begin{tabular}[b]{@{}l@{}}Overlap,\\frontier\end{tabular} & \begin{tabular}[b]{@{}l@{}}SKQD, 1000\\shots: HF /\\frontier\end{tabular} & \begin{tabular}[b]{@{}l@{}}SKQD, 5000\\shots: HF /\\frontier\end{tabular} \\
\midrule\noalign{}
\endhead
\bottomrule\noalign{}
\endlastfoot
d = 3.60 Å & 0.0 & 1.798 / 0.203 & 0.877 & 0.966 & 1.64 / 1.68 & 0.46 / 0.68 \\
d = 3.20 Å & 4.1 & 1.798 / 0.203 & 0.877 & 0.957 & 1.66 / 2.26 & 0.52 / 0.57 \\
d = 2.90 Å & 9.1 & 1.798 / 0.203 & 0.877 & 0.941 & 1.76 / 1.90 & 0.64 / 0.70 \\
d = 2.60 Å & 17.6 & 1.799 / 0.202 & 0.878 & 0.928 & 1.56 / 2.10 & 0.67 / 0.76 \\
d = 2.30 Å (λ = 0) & 34.0 & 1.805 / 0.198 & 0.879 & 0.929 & 2.18 / 2.26 & 0.76 / 0.77 \\
λ = 0.2 & 41.5 & 1.801 / 0.202 & 0.876 & 0.924 & 2.13 / 2.43 & 0.70 / 0.76 \\
λ = 0.4 & 54.9 & 1.796 / 0.208 & 0.871 & 0.921 & 2.32 / 2.36 & 0.66 / 0.74 \\
λ = 0.6 & 70.9 & 1.785 / 0.228 & 0.855 & 0.928 & 2.39 / 2.54 & 0.69 / 0.74 \\
λ = 0.8 & 77.8 & 1.685 / 0.337 & 0.791 & 0.936 & 2.66 / 2.42 & 0.64 / 0.72 \\
λ = 1.0 & 84.3 & 1.547 / 0.465 & 0.713 & 0.959 & 2.24 / 2.26 & 0.72 / 0.66 \\
\end{longtable}}

The HOMO/LUMO-based CAS(10e,10o) also shows multireference character, with frontier NOONs between 1.19/0.82 and 1.75/0.28. However, the CASSCF optimization selects different orbitals at different points. As a result the CASSCF energy along the path is not monotonic; for example it is 33.4 kcal/mol at 2.60 Å and 9.0 kcal/mol at 2.30 Å. The NEVPT2 profile is smoother, but the occupation of the weakly occupied natural orbital drops from 0.45 to 0.28 at 2.30 Å and returns to 0.46 at λ = 0.4, although the geometry of ozone does not change. The CAS(10e,10o) and CAS(12e,12o) spaces above differ in size and in orbital optimization, so their difference cannot be assigned to the choice of orbitals alone. We therefore compare the two choices under the same conditions: CASCI(10e,10o) on the same geometries, with the same RHF reference and no orbital optimization, using either the five highest occupied and five lowest unoccupied canonical orbitals or the five highest occupied and five lowest unoccupied AVAS orbitals (Table 4). With canonical orbitals the ground state is almost single-reference during the approach (c\textsubscript{0}\textsuperscript{2} = 0.99--1.00, frontier occupations 1.99/0.01). The diradical character of ozone appears only when the reaction itself brings ozone into the frontier window, and c\textsubscript{0}\textsuperscript{2} falls to 0.61 at λ = 1.0. With AVAS orbitals the diradical character is present at every point (c\textsubscript{0}\textsuperscript{2} = 0.72--0.88), and the CASCI energy is lower by 76--79 mEh during the approach and by 3--54 mEh during the H transfer. The CASCI(10e,10o) energy rises monotonically with AVAS orbitals except for a 1.0 kcal/mol decrease at λ = 1.0, while with canonical orbitals it falls by 12 kcal/mol between λ = 0.6 and 1.0. In the same-size comparison, the reaction-center orbitals therefore capture the static correlation of ozone that the HOMO/LUMO window misses. Both calculations use the same geometry, the same RHF orbitals before selection, ten active electrons and a core energy computed in the same way from the doubly occupied inactive orbitals; only the choice of the ten active orbitals differs. Because CASCI is variational in a fixed orbital space, the lower energy shows that the AVAS window recovers more correlation energy. It does not by itself show that the reaction profile is more accurate. The larger CAS(12e,12o) space of Table 3 contains the AVAS(10e,10o) window, and its frontier NOONs during the approach (1.80/0.20) agree with the AVAS values (1.78/0.22) rather than with the canonical values (1.99/0.01). In order to include dynamic correlation, we add strongly contracted NEVPT2 to both CASCI(10e,10o) calculations (Table 4). After NEVPT2 the profile from the HOMO/LUMO window also rises monotonically, from 0 to 57.1 kcal/mol, and the two profiles differ by at most 6.5 kcal/mol along the path. The NEVPT2 total energy is lower with the HOMO/LUMO window by 8--26 mEh, but NEVPT2 is not variational, so this difference does not rank the two windows. The reaction-center orbitals therefore matter for the static correlation captured in the active space, while their effect on a perturbatively corrected profile is a few kcal/mol in this model. A reference space that contains both windows would be needed to decide which profile is more accurate.

{\scriptsize\setlength{\tabcolsep}{2.2pt}\begin{longtable}[]{@{}llllllll@{}}
\caption{Same-size control: CASCI(10e,10o) and SC-NEVPT2 with the same RHF reference and no orbital optimization, using canonical HOMO/LUMO orbitals or AVAS reaction-center orbitals. ΔE is relative to the first point for each choice (rigid geometries, not a barrier). The orbitals are selected independently at each point by the same rule, without tracking. At λ = 1.0 AVAS selects 15 instead of 16 orbitals; the five highest occupied and five lowest unoccupied of these form the window, so the reduced space is not affected. The frontier NOONs of the two CASCI calculations are given in the text.}\tabularnewline
\toprule\noalign{}
\begin{tabular}[b]{@{}l@{}}Point\end{tabular} & \begin{tabular}[b]{@{}l@{}}HOMO/LUMO: ΔE\\CASCI\\(kcal/mol)\end{tabular} & \begin{tabular}[b]{@{}l@{}}HOMO/LUMO: ΔE\\NEVPT2\\(kcal/mol)\end{tabular} & \begin{tabular}[b]{@{}l@{}}HOMO/LUMO:\\c\textsubscript{0}\textsuperscript{2}\end{tabular} & \begin{tabular}[b]{@{}l@{}}AVAS: ΔE\\CASCI\\(kcal/mol)\end{tabular} & \begin{tabular}[b]{@{}l@{}}AVAS: ΔE\\NEVPT2\\(kcal/mol)\end{tabular} & \begin{tabular}[b]{@{}l@{}}AVAS: c\textsubscript{0}\textsuperscript{2}\end{tabular} & \begin{tabular}[b]{@{}l@{}}E(AVAS) −\\E(HOMO/LUMO),\\CASCI (mEh)\end{tabular} \\
\midrule\noalign{}
\endfirsthead
\toprule\noalign{}
\begin{tabular}[b]{@{}l@{}}Point\end{tabular} & \begin{tabular}[b]{@{}l@{}}HOMO/LUMO: ΔE\\CASCI\\(kcal/mol)\end{tabular} & \begin{tabular}[b]{@{}l@{}}HOMO/LUMO: ΔE\\NEVPT2\\(kcal/mol)\end{tabular} & \begin{tabular}[b]{@{}l@{}}HOMO/LUMO:\\c\textsubscript{0}\textsuperscript{2}\end{tabular} & \begin{tabular}[b]{@{}l@{}}AVAS: ΔE\\CASCI\\(kcal/mol)\end{tabular} & \begin{tabular}[b]{@{}l@{}}AVAS: ΔE\\NEVPT2\\(kcal/mol)\end{tabular} & \begin{tabular}[b]{@{}l@{}}AVAS: c\textsubscript{0}\textsuperscript{2}\end{tabular} & \begin{tabular}[b]{@{}l@{}}E(AVAS) −\\E(HOMO/LUMO),\\CASCI (mEh)\end{tabular} \\
\midrule\noalign{}
\endhead
\bottomrule\noalign{}
\endlastfoot
d = 3.60 Å & 0.0 & 0.0 & 0.992 & 0.0 & 0.0 & 0.878 & −76.4 \\
d = 3.20 Å & 5.8 & 5.1 & 0.996 & 4.1 & 2.6 & 0.878 & −79.1 \\
d = 2.90 Å & 11.0 & 8.2 & 0.996 & 9.1 & 5.9 & 0.878 & −79.4 \\
d = 2.60 Å & 17.3 & 9.9 & 0.990 & 17.4 & 11.4 & 0.879 & −76.2 \\
d = 2.30 Å (λ = 0) & 19.2 & 15.1 & 0.938 & 33.8 & 21.6 & 0.882 & −53.1 \\
λ = 0.2 & 27.5 & 22.4 & 0.937 & 41.5 & 28.0 & 0.880 & −54.0 \\
λ = 0.4 & 39.3 & 34.9 & 0.923 & 55.3 & 38.5 & 0.877 & −50.8 \\
λ = 0.6 & 46.8 & 49.7 & 0.865 & 72.8 & 48.7 & 0.867 & −35.0 \\
λ = 0.8 & 41.3 & 56.1 & 0.723 & 82.0 & 52.1 & 0.806 & −11.5 \\
λ = 1.0 & 34.9 & 57.1 & 0.607 & 81.0 & 52.1 & 0.719 & −3.1 \\
\end{longtable}}

AVAS selects 16 orbitals at every point except λ = 1.0, where it selects 15. Since equal numbers do not imply the same orbitals, we also compare the CAS(12e,12o) windows of neighboring points. With the atomic orbitals moving with their atoms, the smallest singular value of the overlap matrix between the two 12-orbital windows is at least 0.92 for every pair of neighboring points (mean singular value 0.99--1.00). The windows therefore span essentially the same space along the path, although individual orbitals rotate within the window near λ = 0.2 and λ = 1.0. We use the reaction-center space for the SKQD analysis.

The frontier state has a larger overlap with the ground state than the HF determinant at every point, 0.92--0.97 compared with 0.71--0.88 (Table 3). This difference appears directly in SQD (Fig. 2). With the HF initial state the SQD error is 91--113 mEh, because sampling a single determinant returns only that determinant. With the frontier state the error is 28--63 mEh. The gain is largest at the two ends of the path, where the frontier overlap is highest (0.966 and 0.959), and smallest near d = 2.30 Å, where it is 0.92--0.93. The same trend is found in CAS(10e,10o), where the SQD error is 239--307 mEh from HF and 94--160 mEh from the frontier state.

\begin{figure}[tbp]
\centering
\includegraphics[width=\columnwidth]{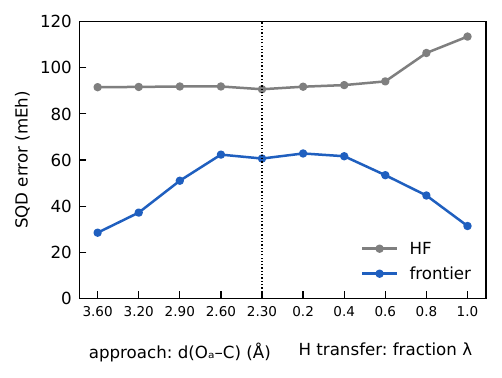}
\caption{SQD error along the rigid ozone path. Simulated sampling, CAS(12e,12o), 10 points, 5000 shots.}
\label{fig:2}
\end{figure}

With K = 8 the advantage disappears. The SKQD errors from the two initial states are 1.6--2.7 mEh with 1000 shots per state and 0.5--0.8 mEh with 5000 shots (Table 3). The frontier state gives a slightly larger median error at 9 of the 10 points, by at most 0.6 mEh with 1000 shots and 0.2 mEh with 5000 shots. With 20 seeds at the two end points these differences lie within the 95\% intervals (Fig. 3), and we regard the two initial states as equivalent at K = 8. A similar small difference was found for the ligand exchange (Table 2).

In order to find where the advantage ends, we vary K at all ten points of the two paths; Fig. 3 shows the two end points. Here each setting is repeated with 20 seeds, and two shot budgets are compared: 1000 shots per Krylov state, so that the total M = KN\textsubscript{s} grows with K, and a fixed total of M = 8000 shots divided equally among the K states. At K = 1 the frontier state gives the lower error at every point, by a factor of 1.5--3.6, and the bootstrap intervals never overlap. At the end points the error falls from 91.5 to 28.5 mEh at d = 3.60 Å and from 113.4 to 31.4--31.6 mEh at λ = 1.0. At K = 2 with 1000 shots per state the frontier median is still lower at 9 of 10 points, by up to a factor of 2.1 at d = 2.90 Å. The HF intervals are wide, however (upper limits 31--72 mEh), because the result depends on whether a few important double excitations are sampled, and the two intervals overlap at 8 of 10 points. With 8000 shots in total the two medians at K = 2 differ by at most 4 mEh, and each initial state is lower at five points. For K ≥ 4 the two initial states agree within 1.7 mEh under both budgets, with no consistent sign, and at K = 8 both reach 1.4--2.5 mEh (numerical values in Tables B1--B3). At a fixed total budget the error decreases with K for both initial states, so the shots spent on the Krylov states are not wasted. The frontier initial state is therefore most useful when only K = 1 is affordable, that is, when the circuit depth limits the calculation to the initial state itself. At K = 2 it keeps a smaller advantage only when the number of shots per state is fixed.

The origin of this K dependence is the size of the sampled subspace. At K = 1 the Hartree--Fock samples span a single determinant at every point and at every shot count, because sampling one determinant returns that determinant, whereas the frontier samples span three to six alpha strings. We note that the frontier support at K = 1 is the determinant set of a four-orbital complete active space, which is enumerated classically at no cost, so the K = 1 comparison is a classical baseline rather than a statement about the device. At K = 8 with 1000 shots per state the two initial states span 34--73 and 27--69 strings respectively, which is the same to within the scatter. The time evolution equalizes what the initial state had made unequal.

Comparing the two at equal subspace dimension confirms this reading. Interpolating the error against the dimension of the product space that the samples span, the two initial states differ by $-18$ to $+4$ per cent across the ten points, with a mean of $-4$ per cent, which the interpolation does not resolve from zero. The advantage that the frontier state shows at small K is therefore mainly an advantage in how quickly the sampled subspace fills. Whether a smaller advantage in the quality of a subspace of a given size also survives is left open here. Which of the two matters depends on the binding resource: shots on a device, or the classical diagonalization that the subspace dimension controls.

\begin{figure*}[tbp]
\centering
\includegraphics[width=\textwidth]{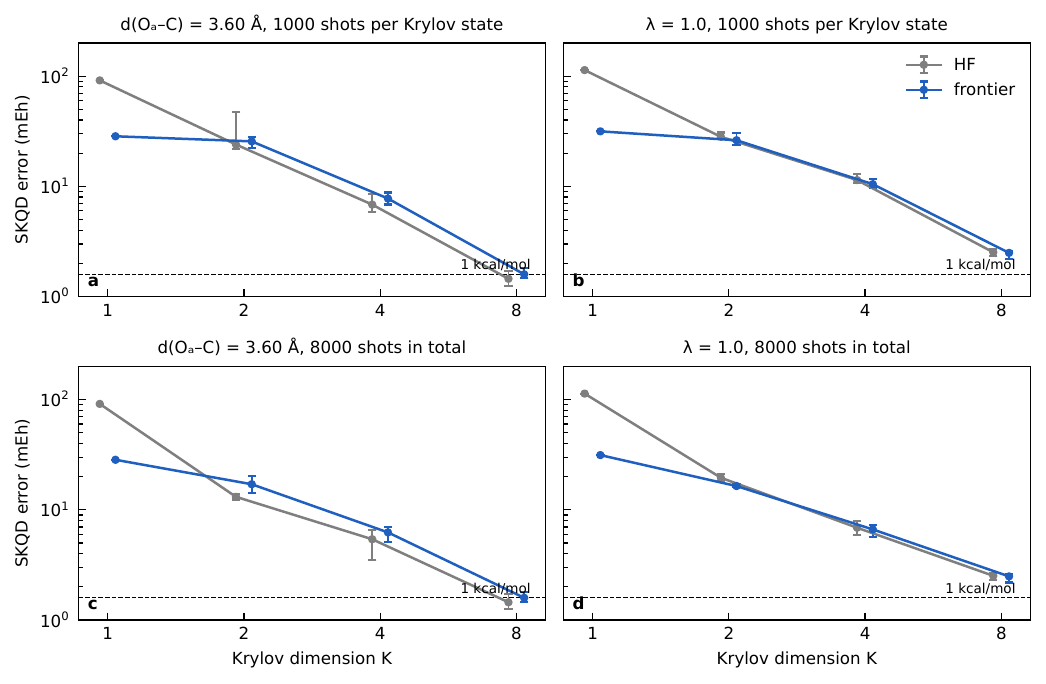}
\caption{SKQD error against Krylov dimension at the two ends of the path. Simulated sampling, CAS(12e,12o), 20 seeds with 95\% bootstrap intervals; top row 1000 shots per Krylov state, bottom row 8000 shots in total.}
\label{fig:3}
\end{figure*}

\subsection{Hardware runs and a noise control}

Fig. 4 shows the circuit used for the frontier state. The X gates fill the doubly occupied core orbitals. The block U\textsubscript{pair} prepares the superposition Σ\textsubscript{l} c\textsubscript{l}\textbar l⟩ of the pair configurations l on the four α window qubits, with amplitudes c\textsubscript{l} taken from the frontier state of each geometry. The four CNOT gates then copy each α occupation to the β qubit of the same orbital, which gives \textbar ψ\textsubscript{pair}⟩ = Σ\textsubscript{l} c\textsubscript{l} \textbar l⟩\textsuperscript{α} \textbar l⟩\textsuperscript{β}. U\textsubscript{pair} contains 15 CNOT gates before transpilation. The circuit structure is the same at all ten points, and only the rotation angles in U\textsubscript{pair} change.

\begin{figure*}[tbp]
\centering
\includegraphics[width=\textwidth]{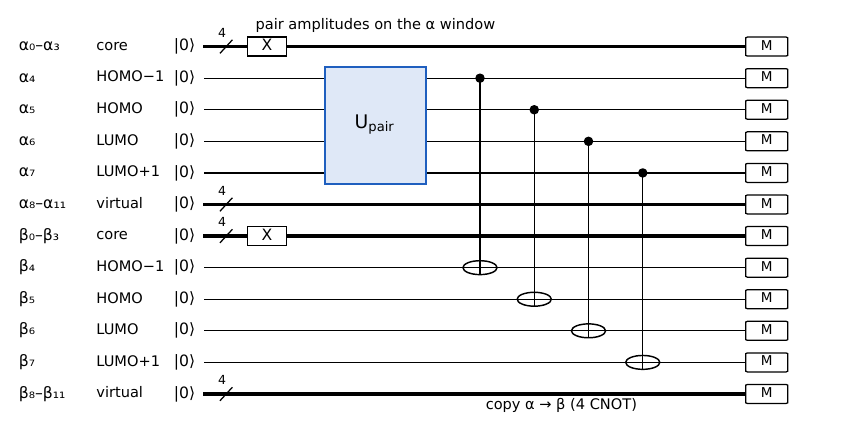}
\caption{Circuit for the paired frontier state on 24 qubits. U\textsubscript{pair} prepares the pair amplitudes c\textsubscript{l} of each geometry on the four α window qubits; the HF circuit consists of X gates only.}
\label{fig:4}
\end{figure*}

Fig. 5 compares the hardware results with noiseless sampling. On ibm\_cleveland, 90--91\% of the HF bitstrings and 83--85\% of the frontier bitstrings have the correct numbers of α and β electrons. After configuration recovery the SQD error is 70.8--101.1 mEh from the HF determinant and 16.5--26.7 mEh from the frontier circuit. Taken alone, this would suggest a reduction by a factor of 3.1--5.5. However, the frontier errors on hardware are lower than the noiseless values of the same circuit (28.5--62.9 mEh), so the device noise contributes to the result, and a control is needed to separate the two effects.

\begin{figure}[tbp]
\centering
\includegraphics[width=\columnwidth]{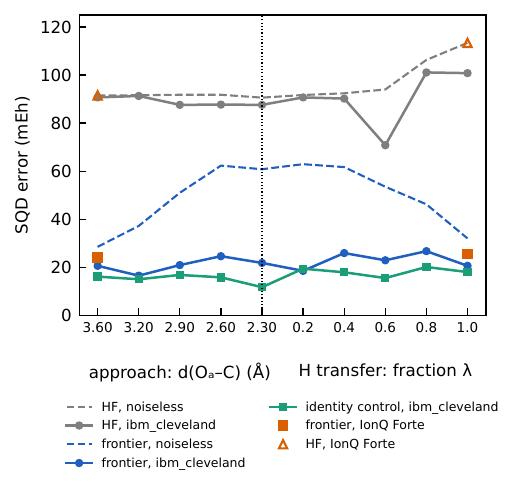}
\caption{SQD (K = 1) error along the ozone path on ibm\_cleveland for the HF circuit, the frontier circuit and the identity control (HF followed by identity-equivalent CNOT pairs on the window qubits), and in noiseless simulation. 10,000 shots per circuit, configuration recovery, CAS(12e,12o), 10 points.}
\label{fig:5}
\end{figure}

As a control we ran the HF determinant followed by seven pairs of CNOT gates on the window qubits, three α--α pairs and four α--β pairs, with a barrier after each gate so that each pair is ideally the identity. Without noise this circuit returns only the HF determinant. After transpilation it has 23 CZ gates, compared with 20 for the frontier circuit, and a depth of 97 instead of 58--68. On ibm\_cleveland the control gives 11.7--20.1 mEh after configuration recovery, with 25--31 distinct strings (Table 6). It is lower than the frontier result at 9 of the 10 points and higher by 0.9 mEh at the remaining one (λ = 0.2). The control used 29 s of QPU time.

A simulation with a noise model at the level of ibm\_cleveland (CZ depolarizing error 0.18\%, single-qubit error 0.02\%, symmetric readout error 0.43\%) reproduces the hardware values. At the two ends of the path it gives 82.6 and 109.7 mEh from HF, 19.1 and 14.9 mEh from the frontier circuit, and 23.8 and 17.8 mEh from the control. With gate noise alone the control gives 28.4 and 33.0 mEh, close to the window CI (28.4 and 31.4 mEh), because two-qubit gate errors on the window qubits populate the window configurations. With readout noise alone, HF gives 89.5 and 108.8 mEh and the frontier circuit 20.6 and 18.0 mEh. The improvement over HF on hardware is therefore produced by configurations that gate and readout noise create around the window, and at the present noise level the prepared amplitudes of the frontier state add no measurable benefit.

Table 5 separates the effect of the initial state from the effects of subspace size and of configuration recovery. For each circuit it gives the number of distinct strings, the SQD error without and with configuration recovery, a bootstrap interval, and two controls with the same number of strings. Here the α and β strings are pooled into one set, which is used for both spins, so the subspace contains the square of this number of determinants. The bootstrap resamples the measured counts 40 times (multinomial, same total shots) and applies the same estimator as the reported value, the median over three recovery seeds. A resample loses rarely observed bitstrings, so the bootstrap distribution lies above the full-data value. At some points the reported value is therefore slightly below the lower end of the interval, and the intervals are conservative for the size of the error. The intervals of the two initial states do not overlap: the largest upper limit for the frontier state is 59.8 mEh and the smallest lower limit for HF is 70.8 mEh.

In the random control the HF string is kept and the remaining strings are drawn uniformly from all valid strings. Its median over 20 draws is 91--113 mEh, with a standard deviation below 7 mEh, which is essentially the HF value. A larger subspace alone therefore does not explain the frontier result. In the oracle weight-ranked control the strings are ranked by their marginal weight in the exact ground state, which is not available in practice. This control is a reference and not the optimal subspace of that size, because couplings and interference can make another set of strings give a lower Ritz energy. It gives 2--11 mEh for the frontier string counts, and the hardware frontier result lies between the random and the weight-ranked references. The random control shows that the noise-generated strings are not random: they lie near the window, where the ground state has most of its weight.

{\scriptsize\setlength{\tabcolsep}{2.2pt}\begin{longtable}[]{@{}llllllll@{}}
\caption{Hardware SQD (K = 1) in CAS(12e,12o). Strings: distinct α and β strings pooled into one set, before → after configuration recovery (median of three recovery seeds). Errors in mEh relative to the CAS(12e,12o) FCI energy; the recovered error is the median over three recovery seeds. Bootstrap: 40 multinomial resamples of the counts, each with the same estimator. Random control: the HF string plus uniformly drawn valid strings, same count, median and standard deviation over 20 draws. Weight-ranked control: the strings with the largest α + β marginal weight in the exact ground state, same count (an oracle reference, not an optimal subspace). 10,000 shots per circuit on ibm\_cleveland and 2000 on IonQ Forte (mitigated probabilities).}\tabularnewline
\toprule\noalign{}
\begin{tabular}[b]{@{}l@{}}Device, point\end{tabular} & \begin{tabular}[b]{@{}l@{}}Initial state\end{tabular} & \begin{tabular}[b]{@{}l@{}}Strings, raw\\→ recovered\end{tabular} & \begin{tabular}[b]{@{}l@{}}Error, no\\recovery\end{tabular} & \begin{tabular}[b]{@{}l@{}}Error,\\recovered\end{tabular} & \begin{tabular}[b]{@{}l@{}}Bootstrap\\median\\{[}95\% CI{]}\end{tabular} & \begin{tabular}[b]{@{}l@{}}Random\\control,\\median (SD)\end{tabular} & \begin{tabular}[b]{@{}l@{}}Weight-ranked\\control\end{tabular} \\
\midrule\noalign{}
\endfirsthead
\toprule\noalign{}
\begin{tabular}[b]{@{}l@{}}Device, point\end{tabular} & \begin{tabular}[b]{@{}l@{}}Initial state\end{tabular} & \begin{tabular}[b]{@{}l@{}}Strings, raw\\→ recovered\end{tabular} & \begin{tabular}[b]{@{}l@{}}Error, no\\recovery\end{tabular} & \begin{tabular}[b]{@{}l@{}}Error,\\recovered\end{tabular} & \begin{tabular}[b]{@{}l@{}}Bootstrap\\median\\{[}95\% CI{]}\end{tabular} & \begin{tabular}[b]{@{}l@{}}Random\\control,\\median (SD)\end{tabular} & \begin{tabular}[b]{@{}l@{}}Weight-ranked\\control\end{tabular} \\
\midrule\noalign{}
\endhead
\bottomrule\noalign{}
\endlastfoot
IBM, d = 3.60 Å & HF & 5 → 5 & 90.7 & 90.7 & 90.7 {[}90.7, 91.5{]} & 91.5 (1.6) & 18.2 \\
IBM, d = 3.60 Å & frontier & 13 → 21 & 28.2 & 20.6 & 23.4 {[}20.5, 27.5{]} & 91.5 (0.3) & 2.2 \\
IBM, d = 3.20 Å & HF & 7 → 7 & 91.3 & 91.3 & 91.4 {[}91.3, 91.6{]} & 91.6 (0.5) & 13.2 \\
IBM, d = 3.20 Å & frontier & 16 → 21 & 16.7 & 16.5 & 20.0 {[}16.3, 27.7{]} & 91.6 (1.4) & 2.8 \\
IBM, d = 2.90 Å & HF & 6 → 6 & 87.6 & 87.6 & 87.7 {[}87.6, 91.8{]} & 91.8 (0.9) & 18.5 \\
IBM, d = 2.90 Å & frontier & 13 → 18 & 21.1 & 20.9 & 21.5 {[}20.9, 49.5{]} & 91.8 (1.1) & 3.8 \\
IBM, d = 2.60 Å & HF & 5 → 5 & 87.7 & 87.7 & 87.9 {[}87.7, 91.8{]} & 91.8 (0.1) & 24.1 \\
IBM, d = 2.60 Å & frontier & 11 → 19 & 60.4 & 24.6 & 24.8 {[}23.0, 59.8{]} & 91.8 (0.6) & 5.3 \\
IBM, d = 2.30 Å (λ = 0) & HF & 6 → 6 & 87.6 & 87.6 & 88.6 {[}87.6, 90.6{]} & 90.7 (0.3) & 24.2 \\
IBM, d = 2.30 Å (λ = 0) & frontier & 11 → 20 & 57.4 & 21.8 & 25.0 {[}21.9, 54.2{]} & 90.5 (4.6) & 7.7 \\
IBM, λ = 0.2 & HF & 7 → 8 & 90.9 & 90.7 & 90.9 {[}90.7, 91.3{]} & 91.7 (0.5) & 22.2 \\
IBM, λ = 0.2 & frontier & 16 → 23 & 20.5 & 18.5 & 21.9 {[}19.5, 26.1{]} & 91.4 (1.4) & 6.6 \\
IBM, λ = 0.4 & HF & 4 → 4 & 90.2 & 90.2 & 90.3 {[}90.2, 92.4{]} & 92.4 (0.0) & 33.1 \\
IBM, λ = 0.4 & frontier & 14 → 22 & 31.0 & 25.9 & 27.2 {[}26.0, 53.9{]} & 92.3 (0.8) & 7.5 \\
IBM, λ = 0.6 & HF & 9 → 10 & 70.9 & 70.8 & 80.3 {[}70.8, 93.9{]} & 94.0 (6.3) & 19.9 \\
IBM, λ = 0.6 & frontier & 15 → 24 & 32.0 & 22.9 & 24.6 {[}23.1, 42.7{]} & 93.6 (6.8) & 8.6 \\
IBM, λ = 0.8 & HF & 6 → 6 & 101.1 & 101.1 & 102.1 {[}101.1, 106.0{]} & 106.3 (1.1) & 29.8 \\
IBM, λ = 0.8 & frontier & 14 → 24 & 34.3 & 26.7 & 26.9 {[}21.9, 32.6{]} & 105.8 (1.1) & 11.0 \\
IBM, λ = 1.0 & HF & 10 → 10 & 100.8 & 100.8 & 106.4 {[}100.8, 112.3{]} & 113.4 (1.0) & 17.7 \\
IBM, λ = 1.0 & frontier & 14 → 23 & 24.6 & 20.7 & 19.6 {[}18.0, 22.2{]} & 113.3 (1.0) & 9.2 \\
IonQ, d = 3.60 Å & HF & 1 → 1 & 91.5 & 91.5 & 91.5 {[}91.5, 91.5{]} & 91.5 (0.0) & 91.5 \\
IonQ, d = 3.60 Å & frontier & 6 → 12 & 24.1 & 24.0 & 24.1 {[}23.8, 28.4{]} & 91.5 (0.2) & 7.7 \\
IonQ, λ = 1.0 & HF & 1 → 1 & 113.4 & 113.4 & 113.4 {[}113.4, 113.4{]} & 113.4 (0.0) & 113.4 \\
IonQ, λ = 1.0 & frontier & 6 → 13 & 31.5 & 25.4 & 25.4 {[}22.0, 30.4{]} & 113.4 (1.2) & 13.8 \\
\end{longtable}}

Table 6 compares the hardware subspaces with classical subspaces of the same size. The classical selection starts from the HF string and adds, one at a time, the string with the largest Epstein--Nesbet second-order contribution, computed from H alone; the same string set is used for both spins. With the same number of strings as the hardware frontier subspace it gives 1.9--10.3 mEh, close to the oracle weight-ranked reference. With six strings it gives 14.6--29.8 mEh, which is lower than the frontier window CI (28.4--62.5 mEh) at every point. For this active space the frontier window is therefore not the best set of six strings, and a classical selection reaches a lower error than hardware SQD with a subspace of the same size.

{\scriptsize\setlength{\tabcolsep}{2.2pt}\begin{longtable}[]{@{}llllllll@{}}
\caption{SQD (K = 1) error (mEh) on ibm\_cleveland and in classical subspaces of the same size, CAS(12e,12o). Hardware values are medians over three recovery seeds; the number of distinct pooled strings after recovery is given in parentheses. Frontier window CI: the six strings of the frontier window (36 determinants), equal to noiseless frontier SQD with enough shots. Selected CI: Epstein--Nesbet string selection from H alone. Weight-ranked: oracle reference from the exact ground state (Table 5).}\tabularnewline
\toprule\noalign{}
\begin{tabular}[b]{@{}l@{}}Point\end{tabular} & \begin{tabular}[b]{@{}l@{}}HF, hardware\end{tabular} & \begin{tabular}[b]{@{}l@{}}HF + identity\\CX, hardware\\(strings)\end{tabular} & \begin{tabular}[b]{@{}l@{}}Frontier,\\hardware\\(strings)\end{tabular} & \begin{tabular}[b]{@{}l@{}}Frontier\\window CI (6\\strings)\end{tabular} & \begin{tabular}[b]{@{}l@{}}Selected CI,\\6 strings\end{tabular} & \begin{tabular}[b]{@{}l@{}}Selected CI,\\frontier\\string count\end{tabular} & \begin{tabular}[b]{@{}l@{}}Weight-ranked,\\frontier\\string count\end{tabular} \\
\midrule\noalign{}
\endfirsthead
\toprule\noalign{}
\begin{tabular}[b]{@{}l@{}}Point\end{tabular} & \begin{tabular}[b]{@{}l@{}}HF, hardware\end{tabular} & \begin{tabular}[b]{@{}l@{}}HF + identity\\CX, hardware\\(strings)\end{tabular} & \begin{tabular}[b]{@{}l@{}}Frontier,\\hardware\\(strings)\end{tabular} & \begin{tabular}[b]{@{}l@{}}Frontier\\window CI (6\\strings)\end{tabular} & \begin{tabular}[b]{@{}l@{}}Selected CI,\\6 strings\end{tabular} & \begin{tabular}[b]{@{}l@{}}Selected CI,\\frontier\\string count\end{tabular} & \begin{tabular}[b]{@{}l@{}}Weight-ranked,\\frontier\\string count\end{tabular} \\
\midrule\noalign{}
\endhead
\bottomrule\noalign{}
\endlastfoot
d = 3.60 Å & 90.7 & 16.1 (28) & 20.6 (21) & 28.4 & 14.6 & 1.9 & 2.2 \\
d = 3.20 Å & 91.3 & 15.0 (31) & 16.5 (21) & 37.1 & 16.6 & 2.3 & 2.8 \\
d = 2.90 Å & 87.6 & 16.8 (26) & 20.9 (18) & 50.9 & 18.4 & 3.6 & 3.8 \\
d = 2.60 Å & 87.7 & 15.8 (25) & 24.6 (19) & 62.1 & 20.1 & 4.6 & 5.3 \\
d = 2.30 Å (λ = 0) & 87.6 & 11.7 (27) & 21.8 (20) & 60.4 & 23.6 & 7.7 & 7.7 \\
λ = 0.2 & 90.7 & 19.4 (26) & 18.5 (23) & 62.5 & 26.1 & 6.4 & 6.6 \\
λ = 0.4 & 90.2 & 17.9 (27) & 25.9 (22) & 61.3 & 26.5 & 7.3 & 7.5 \\
λ = 0.6 & 70.8 & 15.5 (30) & 22.9 (24) & 53.1 & 27.9 & 8.5 & 8.6 \\
λ = 0.8 & 101.1 & 20.1 (28) & 26.7 (24) & 44.6 & 29.8 & 10.3 & 11.0 \\
λ = 1.0 & 100.8 & 18.0 (25) & 20.6 (23) & 31.4 & 23.2 & 8.5 & 9.2 \\
\end{longtable}}

Configuration recovery lowers the frontier error on ibm\_cleveland from 16.7--60.4 mEh to 16.5--26.7 mEh, while for HF it changes the error by at most 0.2 mEh. Its effect is largest where noise has produced many strings with the wrong electron number, as at d = 2.60 Å and 2.30 Å, and for the control circuit, whose valid fraction is only 68--70\%. For IonQ only mitigated probabilities are available, so a comparison of raw and mitigated counts is not possible.

On the IonQ Forte processor, with the error mitigation of the service, the HF circuit returns only the HF determinant, so its SQD error is equal to the noiseless value, 91.5 mEh at d = 3.60 Å and 113.4 mEh at λ = 1.0. The frontier circuit gives 24.0 and 25.4 mEh, which is lower than its noiseless values (28.5 and 32.0 mEh). The HF circuit contains no two-qubit gate, so we also run the identity control on IonQ at the two end points. In order to keep the identity pairs from being removed by the compiler of the service, they are written in the native gate set as ZZ(θ)ZZ(−θ) pairs, and the control has 14 two-qubit gates, compared with 15 for the frontier circuit. It gives 25.6 mEh at d = 3.60 Å and 30.5 mEh at λ = 1.0, with a valid fraction of 0.82--0.83. The control is thus within 1.6 mEh of the frontier circuit at d = 3.60 Å and 5.1 mEh above it at λ = 1.0, so it recovers 94--98\% of the gain of the frontier circuit over HF. As on ibm\_cleveland, the gain on IonQ comes mainly from the two-qubit gates on the window qubits.

\subsection{A larger active space}

In order to test whether these results depend on the size of the active space, we repeat the noiseless K comparison in CAS(14e,14o). The AVAS orbitals are selected with the same atomic labels, and the window is formed by the same rule with 14 instead of 12 orbitals. The FCI dimension is 11,778,624, about 14 times that of CAS(12e,12o). A Lanczos propagator is costly in this space, so we compute exp(−iHΔt) with a Chebyshev expansion, which stores only three vectors. In CAS(12e,12o) the two propagators give the same sampling probabilities within 2×10\textsuperscript{−9}. The time step, the shot budgets and the 20 seeds are the same as in Sec. 3.2, and K = 1, 2 and 4 are compared at all ten points (Table 7).

The overlaps change little with the active space. The HF determinant has an overlap of 0.71--0.85 with the ground state, and the frontier state 0.89--0.95. However, the four-orbital window now recovers a smaller part of the correlation energy. The window CI error grows from 28--63 mEh in CAS(12e,12o) to 45--88 mEh, and the K = 1 errors grow with it, to 116--130 mEh from HF and 45--88 mEh from the frontier state. At K = 1 the frontier state is again lower at every point, by a factor of 1.3--2.8. At K = 2 with 1000 shots per state the frontier median is lower at all ten points, and the bootstrap intervals are separated at three of them (d = 2.30 Å, λ = 0.6 and λ = 0.8). With 8000 shots in total the two medians at K = 2 differ by at most 4.9 mEh, and each initial state is lower at five points. At K = 4 the two initial states agree within 2.4 mEh under both budgets. The K dependence found in CAS(12e,12o) therefore holds in the larger space.

The classical baseline behaves in the same way. A greedy Epstein--Nesbet selected CI with six strings gives 27.0--53.8 mEh, which is lower than the frontier K = 1 error at every point, and with 40 strings it gives 1.8--10.2 mEh. In this size range the frontier state therefore remains an initialization for low-K sampling, as in CAS(12e,12o).

{\scriptsize\setlength{\tabcolsep}{2.2pt}\begin{longtable}[]{@{}llllllll@{}}
\caption{Noiseless SQD and SKQD in the reaction-center space CAS(14e,14o) (FCI dimension 11,778,624). Overlap = \textbar⟨ψ\textsubscript{0}\textbar Ψ⟩\textbar\textsuperscript{2} for the HF determinant and for the frontier state. Window CI: error of the CI in the four frontier orbitals. SQD and SKQD errors in mEh, median of 20 seeds; K = 1 with 1000 shots. Selected CI: greedy Epstein--Nesbet string selection with 6 and 40 strings.}\tabularnewline
\toprule\noalign{}
\begin{tabular}[b]{@{}l@{}}Point\end{tabular} & \begin{tabular}[b]{@{}l@{}}Overlap: HF /\\frontier\end{tabular} & \begin{tabular}[b]{@{}l@{}}Window CI\end{tabular} & \begin{tabular}[b]{@{}l@{}}K = 1: HF /\\frontier\end{tabular} & \begin{tabular}[b]{@{}l@{}}K = 2, 1000\\per state: HF\\/ frontier\end{tabular} & \begin{tabular}[b]{@{}l@{}}K = 2, 8000\\total: HF /\\frontier\end{tabular} & \begin{tabular}[b]{@{}l@{}}K = 4, 8000\\total: HF /\\frontier\end{tabular} & \begin{tabular}[b]{@{}l@{}}Selected CI:\\6 / 40\\strings\end{tabular} \\
\midrule\noalign{}
\endfirsthead
\toprule\noalign{}
\begin{tabular}[b]{@{}l@{}}Point\end{tabular} & \begin{tabular}[b]{@{}l@{}}Overlap: HF /\\frontier\end{tabular} & \begin{tabular}[b]{@{}l@{}}Window CI\end{tabular} & \begin{tabular}[b]{@{}l@{}}K = 1: HF /\\frontier\end{tabular} & \begin{tabular}[b]{@{}l@{}}K = 2, 1000\\per state: HF\\/ frontier\end{tabular} & \begin{tabular}[b]{@{}l@{}}K = 2, 8000\\total: HF /\\frontier\end{tabular} & \begin{tabular}[b]{@{}l@{}}K = 4, 8000\\total: HF /\\frontier\end{tabular} & \begin{tabular}[b]{@{}l@{}}Selected CI:\\6 / 40\\strings\end{tabular} \\
\midrule\noalign{}
\endhead
\bottomrule\noalign{}
\endlastfoot
d = 3.60 Å & 0.845 / 0.931 & 54.8 & 117.9 / 54.9 & 52.7 / 41.1 & 21.8 / 25.8 & 10.6 / 10.0 & 27.0 / 1.8 \\
d = 3.20 Å & 0.845 / 0.922 & 63.4 & 117.9 / 63.5 & 52.7 / 49.2 & 28.0 / 24.1 & 9.7 / 10.2 & 30.1 / 2.2 \\
d = 2.90 Å & 0.845 / 0.907 & 77.1 & 118.0 / 77.2 & 67.7 / 52.2 & 20.9 / 23.1 & 9.3 / 10.6 & 30.6 / 2.8 \\
d = 2.60 Å & 0.846 / 0.895 & 87.9 & 117.7 / 88.1 & 71.6 / 47.6 & 26.3 / 25.7 & 10.6 / 10.9 & 31.6 / 4.0 \\
d = 2.30 Å (λ = 0) & 0.849 / 0.898 & 85.4 & 115.7 / 85.8 & 68.8 / 48.2 & 24.9 / 27.2 & 11.8 / 12.5 & 34.7 / 6.2 \\
λ = 0.2 & 0.846 / 0.894 & 87.8 & 117.0 / 88.2 & 58.8 / 56.9 & 30.9 / 28.1 & 11.5 / 11.4 & 38.1 / 6.2 \\
λ = 0.4 & 0.841 / 0.892 & 86.8 & 117.9 / 87.2 & 67.5 / 53.4 & 27.4 / 27.6 & 11.5 / 12.0 & 40.7 / 6.9 \\
λ = 0.6 & 0.830 / 0.901 & 77.2 & 118.1 / 77.6 & 71.6 / 58.6 & 31.3 / 30.8 & 13.7 / 12.7 & 41.6 / 8.9 \\
λ = 0.8 & 0.776 / 0.921 & 68.5 & 130.2 / 69.4 & 69.9 / 59.6 & 41.6 / 42.4 & 15.8 / 13.4 & 53.8 / 10.2 \\
λ = 1.0 & 0.709 / 0.949 & 44.7 & 126.7 / 44.8 & 47.5 / 43.2 & 34.9 / 30.0 & 15.7 / 13.9 & 36.5 / 8.0 \\
\end{longtable}}

\subsection{Hardware SKQD with K = 2}

In order to test K = 2 on hardware, we prepare the second Krylov state on ibm\_cleveland. One first-order double-factorized Trotter step of the CAS(12e,12o) Hamiltonian needs 3.0×10\textsuperscript{4} CZ gates on the heavy-hex layout when the factorization is truncated at 0.03 (rank 11), and 6.5×10\textsuperscript{4} at 0.01. With a median CZ error of about 0.17\%, such circuits have no measurable fidelity. We therefore keep only the leading term of the factorization (rank 1). In noiseless simulation this step has a fidelity of 0.80--0.98 with the exact state exp(−iHΔt)\textbar ψ\textsubscript{0}⟩, and its K = 2 error with 1000 shots per state is 10.8--78.1 mEh from HF and 10.3--24.0 mEh from the frontier state (Table 8). After transpilation each circuit has 2595--2645 CZ gates and a two-qubit depth of 606--688. The 20 circuits, for ten points and two initial states, were run with 4000 shots each in one job, which used 29 s of quantum processing time. The samples of the first Krylov state are those of the K = 1 run of Sec. 3.3. The energies use postselection on the electron numbers without configuration recovery.

The measured distribution of the second Krylov state is close to uniform. Almost every shot gives a different bit string (3985--4000 of 4000), and the fraction with the correct electron numbers is 0.035--0.053, compared with 0.051 for uniformly random bit strings. The circuit fidelity estimated from the CZ errors alone is about 1\%. Nevertheless the K = 2 error is lower than at K = 1: 3.5--17.4 mEh from HF, except 52.6 mEh at d = 2.90 Å, and 9.2--15.3 mEh from the frontier state. The reason is the number of strings. The two states together give 228--304 distinct strings, while the first state alone gives only 4--16. In order to test whether these strings carry information from the circuit, we replace the valid shots of the second state by the same number of uniformly random valid configurations (20 seeds). This control gives median errors of 57--94 mEh from HF and 14--49 mEh from the frontier state. The hardware error is below the control median in all 20 cases and below its 95\% range in 14 of them. The device noise is therefore not uniform, and the sampled strings keep part of the structure of the circuit. However, the HF initial state now gives the lower error at 8 of 10 points, so the initial state no longer matters, in agreement with the noiseless results at K = 2. A classical selected CI with 250 strings reaches 0.003--0.04 mEh, two to three orders of magnitude below the hardware K = 2 error with a similar number of strings. On present hardware the second Krylov state thus acts mainly as a source of additional, partly structured configurations. A K = 2 test of the time evolution itself needs a much lower two-qubit error or a much shallower propagator.

{\footnotesize\setlength{\tabcolsep}{2.2pt}\begin{longtable}[]{@{}lllllll@{}}
\caption{Hardware SKQD with K = 2 on ibm\_cleveland, CAS(12e,12o), with a rank-1 double-factorized Trotter step. Errors in mEh from postselected samples without configuration recovery. Strings: distinct α and β strings pooled from both Krylov states. Uniform control: the valid shots of the second Krylov state are replaced by the same number of uniformly random valid configurations, median of 20 seeds. Noiseless rank 1: the same Trotter step simulated exactly, 1000 shots per state, median of 20 seeds. Selected CI: greedy Epstein--Nesbet string selection with 250 strings.}\tabularnewline
\toprule\noalign{}
\begin{tabular}[b]{@{}l@{}}Point\end{tabular} & \begin{tabular}[b]{@{}l@{}}Strings: HF /\\frontier\end{tabular} & \begin{tabular}[b]{@{}l@{}}K = 1,\\hardware: HF\\/ frontier\end{tabular} & \begin{tabular}[b]{@{}l@{}}K = 2,\\hardware: HF\\/ frontier\end{tabular} & \begin{tabular}[b]{@{}l@{}}K = 2,\\uniform\\control: HF /\\frontier\end{tabular} & \begin{tabular}[b]{@{}l@{}}K = 2,\\noiseless\\rank 1: HF /\\frontier\end{tabular} & \begin{tabular}[b]{@{}l@{}}Selected CI,\\250 strings\end{tabular} \\
\midrule\noalign{}
\endfirsthead
\toprule\noalign{}
\begin{tabular}[b]{@{}l@{}}Point\end{tabular} & \begin{tabular}[b]{@{}l@{}}Strings: HF /\\frontier\end{tabular} & \begin{tabular}[b]{@{}l@{}}K = 1,\\hardware: HF\\/ frontier\end{tabular} & \begin{tabular}[b]{@{}l@{}}K = 2,\\hardware: HF\\/ frontier\end{tabular} & \begin{tabular}[b]{@{}l@{}}K = 2,\\uniform\\control: HF /\\frontier\end{tabular} & \begin{tabular}[b]{@{}l@{}}K = 2,\\noiseless\\rank 1: HF /\\frontier\end{tabular} & \begin{tabular}[b]{@{}l@{}}Selected CI,\\250 strings\end{tabular} \\
\midrule\noalign{}
\endhead
\bottomrule\noalign{}
\endlastfoot
d = 3.60 Å & 252 / 236 & 90.7 / 28.2 & 3.5 / 14.2 & 71.0 / 22.1 & 78.1 / 19.3 & 0.003 \\
d = 3.20 Å & 266 / 232 & 91.3 / 16.7 & 6.4 / 11.7 & 70.4 / 14.1 & 57.1 / 17.2 & 0.005 \\
d = 2.90 Å & 248 / 256 & 87.6 / 21.1 & 52.6 / 13.9 & 70.3 / 17.3 & 42.3 / 17.1 & 0.007 \\
d = 2.60 Å & 252 / 228 & 87.7 / 60.4 & 4.4 / 12.6 & 64.1 / 49.2 & 17.9 / 14.7 & 0.011 \\
d = 2.30 Å (λ = 0) & 280 / 240 & 87.6 / 57.4 & 5.2 / 11.3 & 66.2 / 47.1 & 10.8 / 10.3 & 0.019 \\
λ = 0.2 & 278 / 269 & 90.9 / 20.5 & 6.3 / 9.2 & 73.1 / 15.8 & 15.4 / 12.3 & 0.022 \\
λ = 0.4 & 287 / 238 & 90.2 / 31.0 & 9.3 / 15.3 & 57.6 / 23.2 & 11.0 / 10.8 & 0.023 \\
λ = 0.6 & 262 / 262 & 70.9 / 32.0 & 8.7 / 11.7 & 57.2 / 21.6 & 23.3 / 21.4 & 0.031 \\
λ = 0.8 & 304 / 248 & 101.1 / 34.3 & 17.4 / 13.9 & 81.1 / 26.2 & 30.1 / 24.0 & 0.038 \\
λ = 1.0 & 295 / 257 & 100.8 / 24.6 & 4.8 / 11.7 & 93.5 / 18.6 & 22.8 / 18.3 & 0.031 \\
\end{longtable}}

\section{Discussion}

The two reactions show when the frontier orbitals of the reaction center matter. For the ligand exchange the ground state is single-reference. The HF determinant already has an overlap of 0.96--0.97 with the ground state, and neither the active space nor the initial state changes the result. For the ozone reaction the ground state is multireference along the whole path, and the multireference character is located at the reaction center: in the ozone π/π* pair during the approach and in the forming C--H--O unit during the H transfer.

In this model the HOMO/LUMO-based active space also detects the multireference character, because the global HOMO (Hf--C σ) and LUMO (ozone π*) are both at the reaction center. However, its CASSCF orbitals change from point to point, and the resulting energy profile is not smooth. In the same-size CASCI comparison of Table 4, the canonical HOMO/LUMO window misses the diradical character of ozone during the approach, and this character appears only when the reaction brings it into the window. NEVPT2 removes most of this difference from the energy profile, so the advantage of the reaction-center orbitals lies in the description of static correlation inside the active space. This matters for any method that works within the active space, such as SQD. The AVAS space is defined by the reacting atoms, and it stays the same along the path. In larger surface clusters the global HOMO and LUMO may lie away from the reaction site, and we expect the projection onto the reacting atoms to be even more important there. This has not been tested in the present work.

In noiseless sampling the frontier initial state helps when the sampled configurations come mainly from the initial state itself, that is, for K = 1. Appendix A gives the theoretical basis for this behavior, with short proofs. Already at K = 2 the time evolution generates part of the missing configurations from the HF determinant. At this K the frontier state keeps a smaller advantage with 1000 shots per state, mainly between d = 2.90 Å and λ = 0.6, but the two initial states give comparable errors at a fixed total number of shots. For K ≥ 4 they give the same error within the statistical spread under both budgets at all ten points. The same behavior is found in CAS(14e,14o) (Sec. 3.4). The circuit depth of the Krylov state k grows with k, so on present devices only small K is affordable, and this is where the initial state matters most. The same sample-based Krylov approach has also been extended by the author to linear systems of elliptic problems \cite{AhnPark2026}, and it can be combined with other improvements of SQD, such as the cluster-adaptive SQD \cite{Park2026}.

Two comparisons define the scope of this result. First, a classical calculation reaches the same or better accuracy at K = 1. Noiseless frontier SQD with enough shots returns the strings of the frontier window, and its energy is the window CI energy. A classical selected CI with the same six strings gives a lower error at every point, in CAS(12e,12o) and in CAS(14e,14o), and with the string count of the hardware subspace it gives 1.9--10.3 mEh (Table 6). The frontier state is therefore a cheap and physically motivated initialization, which needs only the AVAS orbitals and a 36-dimensional window Hamiltonian, and not a source of quantum advantage in an active space of this size. Second, on present hardware the gain over HF is produced by noise. An HF circuit with identity-equivalent two-qubit gates on the window qubits reaches the same error as the frontier circuit on ibm\_cleveland, and a noise model at the same level reproduces both. On IonQ Forte the same control recovers 94--98\% of the gain of the frontier circuit over HF at the two end points. Gate errors on the window qubits create configurations in the window, and configuration recovery keeps those with the correct electron numbers. The comparison between a circuit with two-qubit gates and the HF determinant, which has none, therefore measures the noise as much as the initial state. We recommend that hardware demonstrations of SQD initial states include such an identity control with a matched two-qubit gate count. The K = 2 run of Sec. 3.5 shows the same effect on a larger scale: its second Krylov state is nearly uniform, and the lower error comes from the number of strings that the noisy circuit adds.

The present study has several limitations. First, the ozone path uses rigid geometries, so the energies are not barriers. A relaxed path would need a multireference geometry optimization. Second, the K-dependence is studied with an exact time evolution on a classical computer, so it includes neither hardware noise nor Trotter error, and on hardware K = 2 is tested only with a rank-1 Trotter step, whose output is close to uniform. Third, the identity control has three more CZ gates and a larger depth than the frontier circuit, so it slightly overstates the noise of the frontier circuit, and on IonQ it was run at the two end points only. Fourth, the models are small clusters with the def2-SVP basis set, and the AVAS space of the ozone system is truncated to CAS(12e,12o), with a noiseless check in CAS(14e,14o); in this size range classical selected CI is accurate, and the regime where sampling-based quantum methods could help lies at larger active spaces. Finally, five seeds are used for the path scans (Table 3 and Fig. 2) and 20 seeds for the K comparison (Fig. 3), so differences below about 0.2 mEh at 5000 shots should not be over-interpreted.

\section{Conclusions}

We have assessed the active space, the initial state and the role of device noise in SQD and SKQD for two model reactions of HfO\textsubscript{2} ALD. The ligand exchange between HfCl\textsubscript{4} and a hydroxylated Hf site is single-reference and serves as a control. The reaction of ozone with a Hf--CH\textsubscript{3} group is multireference at the reaction center, with frontier natural occupations of 1.80/0.20 during the approach, close to those of isolated ozone, and 1.55/0.47 at the end of the H transfer. The main findings are as follows. (1) Reaction-center orbitals from AVAS capture the diradical character of ozone, which a same-size canonical HOMO/LUMO window misses; after NEVPT2 the two energy profiles differ by at most 6.5 kcal/mol. (2) A frontier initial state raises the ground-state overlap to 0.92--0.97 and reduces the noiseless SQD error by a factor of 1.5--3.6 at K = 1 at all ten points; at K = 2 the gain is smaller and vanishes at a fixed total number of shots, and for K ≥ 4 the HF initial state is as good; the same pattern holds in CAS(14e,14o). (3) At K = 1 this gain equals that of a classical CI in the frontier window, and a classical selected CI of the same size is more accurate. (4) On ibm\_cleveland the frontier circuit lowers the SQD error relative to HF by a factor of 3.1--5.5, but an identity-gate control reaches the same error, and on IonQ Forte nearly the same error, so the hardware gain comes from noise-generated configurations; at K = 2 the second Krylov state is nearly uniform, and its additional strings lower the error from either initial state. These results support reaction-center orbitals for active-space construction and the frontier state as an inexpensive initialization for low-K sampling, and they show that hardware SQD comparisons need noise controls. A test in larger active spaces, where classical selected CI becomes costly, and on hardware with K \textgreater{} 1 at a much lower two-qubit error is left for future work.

\appendix

\section{Theoretical foundation: frontier orbitals and sample-based Krylov sampling}

\setcounter{table}{0}\renewcommand{\thetable}{A\arabic{table}}

The sampling theory used here rests on the Galerkin sampling theory of sample-based quantum Krylov solvers of Ref. \cite{AhnPark2026}, combined with the frontier-orbital picture of Fukui \cite{Fukui1952}. The combination is developed in Ref. \cite{AhnDrug2026}. This appendix restates the results that the present work uses, fixes the notation of Table A1, and then gives the two parts specific to this study: the selection rules that justify the filters of Sec.~2.5, and a numerical check of the bounds for the ozone path.

\subsection{Notation and the results used}

Let $|z\rangle$ denote the Slater determinants built from a chosen set of active orbitals. A different orbital set is reached by an orbital rotation with an efficient circuit, so the choice of active orbitals is the choice of measurement basis. The canonical HOMO/LUMO orbitals and the AVAS reaction-center orbitals are two points on the Grassmann manifold of active subspaces, and AVAS selects its point by projection onto the valence atomic orbitals of the reacting atoms \cite{Sayfutyarova2017}.

For the Krylov states $|\psi_k\rangle = \exp(-iHk\Delta t)|\psi_0\rangle$, $k = 0,\ldots,K-1$, sampled with $M/K$ shots each, the outcome law is

\begin{equation}
q(z) = \frac{1}{K}\sum_{k=0}^{K-1} \lvert \langle z \mid \psi_k \rangle \rvert^2
\tag{A1}
\end{equation}

We write $H = \sum_n E_n |\Phi_n\rangle\langle\Phi_n|$, $\beta_n = \langle\Phi_n|\psi_0\rangle$, $c(z) = \langle z|\Phi_0\rangle$, and $\gamma_0 = |\beta_0|^2$ for the ground-state overlap of the initial state. $S$ is the set of sampled determinants after the $\alpha/\beta$ string union, $V(S)$ its span, and $E(S)$ the lowest eigenvalue of $H$ in $V(S)$.

The five results used below are elementary. We state them with short proofs so that this appendix is self-contained; they are also collected in Ref. \cite{AhnDrug2026}.

\emph{(i) Ritz optimality.} $E(S)$ is the minimum of the Rayleigh quotient over $V(S)$, $E(S) \ge E_0$, and $E(S') \le E(S)$ whenever $S \subseteq S'$. The first statement is the Courant--Fischer characterization of the lowest eigenvalue of the projected Hamiltonian. The second follows because $V(S)$ is a subspace of the full space, and the third because $S \subseteq S'$ gives $V(S) \subseteq V(S')$, so the minimum over the larger space is no larger.

\emph{(ii) Energy error.} With $w(S)$ the ground-state weight outside $S$ and $E_{\max}$ the largest eigenvalue of $H$ in the same particle-number and $S_z$ sector,

\begin{equation}
E(S) - E_0 \le (E_{\max} - E_0)\,w(S)
\tag{A2}
\end{equation}

Let $P$ project onto $V(S)$ and $Q = 1 - P$, so that $w(S) = \lVert Q|\Phi_0\rangle \rVert^2$. Taking $P|\Phi_0\rangle / \lVert P|\Phi_0\rangle \rVert$ as a trial vector gives $E(S) \le \langle\Phi_0|PHP|\Phi_0\rangle / (1 - w)$. Since $(H - E_0)|\Phi_0\rangle = 0$ and $PQ = 0$, we obtain $\langle\Phi_0|PHP|\Phi_0\rangle = E_0 (1 - w) + \langle\Phi_0|Q(H - E_0)Q|\Phi_0\rangle$. We now bound the last term. Write $Q|\Phi_0\rangle = w|\Phi_0\rangle + |u_\perp\rangle$ with $\langle\Phi_0|u_\perp\rangle = 0$. Since $\lVert Q|\Phi_0\rangle \rVert^2 = w$, we obtain $\lVert u_\perp \rVert^2 = w(1 - w)$. The operator $H - E_0$ annihilates $|\Phi_0\rangle$, so $\langle\Phi_0|Q(H - E_0)Q|\Phi_0\rangle = \langle u_\perp|(H - E_0)|u_\perp\rangle \le (E_{\max} - E_0)\,w(1 - w)$. The factor $1 - w$ cancels the denominator, which gives (A2). Equality holds for a two-level system, so the bound is sharp.

\emph{(iii) High-probability budget.} Let $\mathcal{E}(\varepsilon)$ be a set of determinants of missed weight at most $\varepsilon < 1$, and $q_{\min}(\varepsilon)$ the smallest $q(z)$ on it. For independent shots and $0 < \delta < 1$,

\begin{equation}
M \ge \frac{\ln\left( \lvert \mathcal{E}(\varepsilon) \rvert / \delta \right)}{q_{\min}(\varepsilon)}
\tag{A3}
\end{equation}

suffices, with probability at least $1-\delta$, to observe every element of $\mathcal{E}(\varepsilon)$, whereupon $E(S) - E_0 \le (E_{\max} - E_0)\,\varepsilon$. A given $z$ is missed by $M$ independent shots with probability $(1 - q(z))^M \le \exp(-M q_{\min})$, and a union bound over the $\lvert \mathcal{E}(\varepsilon) \rvert$ elements makes the total failure probability at most $\delta$ under (A3). Observing all of $\mathcal{E}(\varepsilon)$ gives $w(S) \le \varepsilon$, and (A2) then gives the stated bound. Because the product closure adds determinants that were not sampled, (A3) is a conservative sufficient condition, and shots and determinants are not in one-to-one correspondence.

\emph{(iv) Dephased law.} If $E_0$ is nondegenerate and $q^{\infty}(z)$ denotes the dephased outcome law, then $q^{\infty}(z) \ge \gamma_0 |c(z)|^2$. Dephasing removes the cross terms of (A1), leaving $q^{\infty}(z) = \sum_n |\beta_n|^2 |\langle z|\Phi_n\rangle|^2$, and keeping only the $n = 0$ term gives the inequality. Substituted into (A3), the sufficient budget in the dephased limit becomes $M \ge \ln[|\mathcal{E}(\varepsilon)|/\delta]/(\gamma_0 c^2_{\min})$, so the initial state enters only through $\gamma_0$.

\emph{(v) Short-time support growth.} For $z$ outside the support of $\psi_0$ and $k\Delta t\,|\langle z|H|\psi_0\rangle| \ll 1$,

\begin{equation}
\lvert \langle z \mid \psi_k \rangle \rvert^2 \approx (k\Delta t)^2\, \lvert \langle z \mid H \mid \psi_0 \rangle \rvert^2
\tag{A4}
\end{equation}

\emph{(vi) Overlap of the frontier state.} Let $W$ be the window space, $P$ its projector, and let $\tilde{H} = PHP$ have the nondegenerate ground state $\chi$, the frontier state, and first excited eigenvalue $\tilde{E}_1$. With $\omega = \|P\Phi_0\|^2$ the window weight and $\eta_\perp = \|PH(1-P)\Phi_0\|$,

\begin{equation}
\lvert \langle \chi \mid \Phi_0 \rangle \rvert^2 \ge \omega - \frac{\eta_\perp^2}{(\tilde{E}_1 - E_0)^2}
\tag{A5}
\end{equation}

The frontier window itself is a design choice rather than a theorem. In the M{\o}ller--Plesset partitioning the first-order amplitude of a double excitation carries the orbital-energy denominator in its denominator, which is smallest for the highest occupied and lowest unoccupied orbitals; for comparable integrals the largest ground-state amplitudes therefore lie in the frontier window. This is the perturbative content of Fukui's observation \cite{Fukui1952}, and it is a heuristic. Near-degeneracy and strong correlation can override the denominators. In this work it motivates the window, and the hypothesis that the window gives a useful initial state is tested by (A5), by the numerical results, and by the classical and hardware controls of Sec.~3.3.

\subsection{Consequences for the present algorithm}

Result (i) has three consequences here. The subspace is the Cartesian product of the sampled $\alpha$ and $\beta$ string sets, so the nesting $S \subseteq S'$ holds whenever the string sets are nested. First, the symmetric $\alpha/\beta$ string union enlarges both string sets and cannot raise the error. Second, the electron-number filter removes shots, not strings that also occur in accepted shots; it changes $E(S)$ only through strings that occur solely in rejected shots, and by Proposition A.1 below such shots cannot come from the ideal Krylov states. Third, for a fixed set of accepted shots, configuration recovery only adds strings, so the added strings, including those produced by hardware noise, cannot raise the error and can only lower it. This is why the hardware errors of Sec.~3.3 lie below the noiseless values, and the identity control of Sec.~3.3 shows that this mechanism accounts for the whole gain over HF on ibm\_cleveland.

Dephasing requires $K\,|\sin[(E_n - E_0)\Delta t/2]| \gg 1$ for the pairs that carry the ground state. With $\Delta t = \pi/(E_{\max} - E_0)$ this means $K \gg 2(E_{\max} - E_0)/[\pi(E_n - E_0)]$, which is 73--118 for the lowest singlet excitation in our examples (Table A1). At $K \le 8$ the outcome law is therefore far from dephased, and the convergence seen in Fig.~3 comes from the growth of the sampled support rather than from the dephased floor of result (iv). At $K = 1$ the law reduces to $q(z) = |\langle z|\psi_0\rangle|^2$: a determinant outside the support of $\psi_0$ is never observed, and for the HF initial state $E(S) = E(\mathrm{HF})$.

Result (v) explains the $K$-dependence of Fig.~3. The HF Krylov states acquire the frontier double excitation at a rate set by its coupling to HF, and with $M/K$ shots per state the expected number of its observations in the first $K$ states is $(M/K)(\Delta t)^2 |\langle z|H|\mathrm{HF}\rangle|^2 (0^2 + 1^2 + \cdots + (K-1)^2)$. The frontier state contains that determinant already at $k = 0$. The approximation in (A4) neglects interference between paths and higher-order terms, whose relative size is of order $(k\Delta t\sigma)^2$ with $\sigma = \|(H - \langle H\rangle)\psi_0\|$. For the HF state $\sigma = 0.280$~E$_\mathrm{h}$ at $d = 3.60$~\AA{} and $0.252$~E$_\mathrm{h}$ at $\lambda = 1.0$, so $k\Delta t\sigma = 0.06$--$0.18$ and $0.08$--$0.23$ for $k = 1$--3, and the remainder is at most about 5\%.

The HF determinant belongs to $W$, so $|c(\mathrm{HF})|^2 \le \omega$, and (A5) shows that the frontier state has the larger overlap whenever the window weight beyond HF exceeds $\eta_\perp^2/(\tilde{E}_1 - E_0)^2$. Combined with result (iv), the frontier state lowers the dephased sampling budget by the factor $\gamma_0(\mathrm{FR})/\gamma_0(\mathrm{HF})$, which is 1.10 at $d = 3.60$~\AA{} and 1.35 at $\lambda = 1.0$. This modest factor is consistent with the nearly equal SKQD errors of the two initial states at $K = 8$.

\subsection{Symmetries and approximation classes}

\textbf{Proposition A.1 (Selection rules).} Let an operator Q commute with H, let Qψ\textsubscript{0} = χ\textsubscript{0}ψ\textsubscript{0}, and let Q be diagonal in the determinant basis with eigenvalue χ(z) on \textbar z⟩. Then q(z) = 0 for every z with χ(z) ≠ χ\textsubscript{0}.

\emph{Proof.} This is Proposition 4.3(ii) of Ref. \cite{AhnPark2026} with A replaced by H. □

The numbers of α and β electrons satisfy Proposition A.1, so the electron-number filter removes only shots produced by noise. For a singlet ground state and an initial state that is symmetric under the exchange of α and β strings, every Krylov state has the same symmetry, and q(α, β) = q(β, α). This justifies the symmetric α/β string union. Seniority is not conserved by H, so the paired approximation of Sec. 2.5 is a choice of initial state and not a filter.

Following Sec. 4.6 of Ref. \cite{AhnPark2026}, the approximations of this work fall into two classes. Class I approximations change H: the basis set, the truncation of the AVAS space to CAS(12e,12o), and the rigid geometries. Class II approximations change only the sampler: the paired approximation of the frontier state, Trotter error, and gate and readout noise. By Corollary 4.6 of Ref. \cite{AhnPark2026} and result (i) above, Class II approximations leave the Ritz energy on a given set unchanged and act only through the outcome law q. If each shot is replaced by noise with probability p, the sufficient budget increases at most by the factor 1/(1 − p) (Corollary 3.5 of Ref. \cite{AhnPark2026}; see also Ref. \cite{AhnDrug2026}). On ibm\_cleveland 9--17\% of the shots have wrong electron numbers. Because the ideal states lie in the correct number sector, this is the observed rate of unphysical outcomes. It is not a universal bound on p, which depends on the physical noise channel.

\subsection{Numerical check}

Table A1 lists the quantities of (A2)--(A5) for the two ends of the ozone path. All entries are computed directly from the CAS(12e,12o) FCI ground state, the lowest singlet excited state and the 36-dimensional window Hamiltonian; the bound (A5) is evaluated from its definition, not fitted. At both points the bound (A5) exceeds γ\textsubscript{0}(HF), so (A5) alone guarantees that the frontier state has the larger overlap.

{\footnotesize\setlength{\tabcolsep}{2.2pt}\begin{longtable}[]{@{}lll@{}}
\caption{Quantities of Appendix A in CAS(12e,12o). ℰ(ε) is the smallest set with missed weight ε. The determinant D is the frontier double excitation HOMO\textsuperscript{2} → LUMO\textsuperscript{2}. p\textsubscript{k}(D) is the probability of D in the kth HF Krylov state, and the value in parentheses is the estimate (A4). N(K) is the expected number of observations of D in the first K HF Krylov states with 1000 shots per state.}\tabularnewline
\toprule\noalign{}
\begin{tabular}[b]{@{}l@{}}Quantity\end{tabular} & \begin{tabular}[b]{@{}l@{}}d = 3.60 Å\end{tabular} & \begin{tabular}[b]{@{}l@{}}λ = 1.0\end{tabular} \\
\midrule\noalign{}
\endfirsthead
\toprule\noalign{}
\begin{tabular}[b]{@{}l@{}}Quantity\end{tabular} & \begin{tabular}[b]{@{}l@{}}d = 3.60 Å\end{tabular} & \begin{tabular}[b]{@{}l@{}}λ = 1.0\end{tabular} \\
\midrule\noalign{}
\endhead
\bottomrule\noalign{}
\endlastfoot
E\textsubscript{max} − E\textsubscript{0} (Eh) & 14.66 & 10.45 \\
E\textsubscript{1} − E\textsubscript{0}, lowest singlet excitation (Eh) & 0.079 & 0.092 \\
2(E\textsubscript{max} − E\textsubscript{0})/{[}π(E\textsubscript{1} − E\textsubscript{0}){]} & 118 & 73 \\
γ\textsubscript{0}(HF) & 0.877 & 0.713 \\
Window weight ω & 0.968 & 0.960 \\
γ\textsubscript{0}(FR) & 0.966 & 0.959 \\
Bound (A5) on γ\textsubscript{0}(FR) & 0.895 & 0.816 \\
η⊥ and Ẽ\textsubscript{1} − E\textsubscript{0} (Eh) & 0.021 and 0.078 & 0.020 and 0.053 \\
Size of ℰ(ε) for ε = 0.05, 0.02, 0.01 & 4, 13, 24 & 4, 42, 118 \\
Ground-state weight c(D)\textsuperscript{2} & 0.012 & 0.204 \\
Matrix element of H between D and HF (Eh) & 0.062 & 0.154 \\
p\textsubscript{k}(D) × 10\textsuperscript{3} for k = 1, 2, 3 (estimate A4) & 0.18 (0.18), 0.69 (0.70), 1.52 (1.58) & 2.13 (2.16), 8.28 (8.62), 17.8 (19.4) \\
N(K) for K = 2, 3, 4 & 0.2, 0.9, 2.4 & 2.1, 10.4, 28.2 \\
\end{longtable}}

At λ = 1.0 the coupling of D to HF is 0.154 Eh, and D is expected about twice by K = 2 and about ten times by K = 3. This agrees with the sharp drop of the HF error from 113.4 to 28.2 mEh between K = 1 and K = 2 in Fig. 3. At d(O\textsubscript{a}--C) = 3.60 Å the coupling is 0.062 Eh, and D is expected less than once before K = 4. Nevertheless the median HF error at K = 2 is 23.9 mEh, with a wide interval of 22.0--46.9 mEh. At this point D carries only 1.2\% of the ground state, so no single determinant decides the result. The correlation is instead spread over a small set of determinants of comparable weight. The size of ℰ(ε) is 4, 13 and 24 for ε = 0.05, 0.02 and 0.01, against 4, 42 and 118 at λ = 1.0, where D alone carries 20\% and the remaining weight lies in a long tail. Other double excitations sampled at K = 2 then recover most of the correlation, so D alone does not decide the HF result there. In both cases the estimate (A4) agrees with the propagated probabilities within 10\%. The frontier state contains D from the start, which is the origin of its advantage at small K.

\section{Numerical values of Fig. 3}

\setcounter{table}{0}\renewcommand{\thetable}{B\arabic{table}}

{\footnotesize\setlength{\tabcolsep}{2.2pt}\begin{longtable}[]{@{}lllll@{}}
\caption{SKQD error relative to the CAS(12e,12o) FCI energy, median of 20 seeds with the 95\% bootstrap interval of the median in brackets. At K = 8 both budgets use 1000 shots per state, so the two rows coincide.}\tabularnewline
\toprule\noalign{}
Point & Budget (shots) & K & HF (mEh) & Frontier (mEh) \\
\midrule\noalign{}
\endfirsthead
\toprule\noalign{}
Point & Budget (shots) & K & HF (mEh) & Frontier (mEh) \\
\midrule\noalign{}
\endhead
\bottomrule\noalign{}
\endlastfoot
d = 3.60 Å & 1000 per state & 1 & 91.5 {[}91.5, 91.5{]} & 28.5 {[}28.5, 28.5{]} \\
d = 3.60 Å & 1000 per state & 2 & 23.9 {[}22.0, 46.9{]} & 25.6 {[}22.4, 27.8{]} \\
d = 3.60 Å & 1000 per state & 4 & 6.8 {[}5.8, 8.5{]} & 7.8 {[}6.8, 8.8{]} \\
d = 3.60 Å & 1000 per state & 8 & 1.4 {[}1.2, 1.7{]} & 1.6 {[}1.5, 1.8{]} \\
d = 3.60 Å & 8000 in total & 1 & 91.5 {[}91.5, 91.5{]} & 28.5 {[}28.5, 28.5{]} \\
d = 3.60 Å & 8000 in total & 2 & 13.1 {[}12.4, 13.8{]} & 17.1 {[}14.2, 20.3{]} \\
d = 3.60 Å & 8000 in total & 4 & 5.4 {[}3.5, 6.5{]} & 6.2 {[}5.1, 7.0{]} \\
d = 3.60 Å & 8000 in total & 8 & 1.4 {[}1.2, 1.7{]} & 1.6 {[}1.5, 1.8{]} \\
λ = 1.0 & 1000 per state & 1 & 113.4 {[}113.4, 113.4{]} & 31.6 {[}31.6, 32.0{]} \\
λ = 1.0 & 1000 per state & 2 & 28.2 {[}27.3, 30.8{]} & 26.2 {[}23.7, 30.5{]} \\
λ = 1.0 & 1000 per state & 4 & 11.4 {[}10.8, 12.9{]} & 10.5 {[}9.7, 11.7{]} \\
λ = 1.0 & 1000 per state & 8 & 2.5 {[}2.3, 2.7{]} & 2.5 {[}2.2, 2.6{]} \\
λ = 1.0 & 8000 in total & 1 & 113.4 {[}113.4, 113.4{]} & 31.4 {[}31.4, 31.4{]} \\
λ = 1.0 & 8000 in total & 2 & 19.6 {[}18.1, 21.1{]} & 16.4 {[}16.1, 17.3{]} \\
λ = 1.0 & 8000 in total & 4 & 6.9 {[}5.9, 7.8{]} & 6.6 {[}5.7, 7.3{]} \\
λ = 1.0 & 8000 in total & 8 & 2.5 {[}2.3, 2.7{]} & 2.5 {[}2.2, 2.6{]} \\
\end{longtable}}

{\scriptsize\setlength{\tabcolsep}{2.2pt}\begin{longtable}[]{@{}lllllllll@{}}
\caption{Median SKQD error (mEh) at all ten points with 1000 shots per Krylov state, 20 seeds. The 95\% bootstrap intervals are given with the deposited data.}\tabularnewline
\toprule\noalign{}
\begin{tabular}[b]{@{}l@{}}Point\end{tabular} & \begin{tabular}[b]{@{}l@{}}K = 1\\HF\end{tabular} & \begin{tabular}[b]{@{}l@{}}K = 1\\frontier\end{tabular} & \begin{tabular}[b]{@{}l@{}}K = 2\\HF\end{tabular} & \begin{tabular}[b]{@{}l@{}}K = 2\\frontier\end{tabular} & \begin{tabular}[b]{@{}l@{}}K = 4\\HF\end{tabular} & \begin{tabular}[b]{@{}l@{}}K = 4\\frontier\end{tabular} & \begin{tabular}[b]{@{}l@{}}K = 8\\HF\end{tabular} & \begin{tabular}[b]{@{}l@{}}K = 8\\frontier\end{tabular} \\
\midrule\noalign{}
\endfirsthead
\toprule\noalign{}
\begin{tabular}[b]{@{}l@{}}Point\end{tabular} & \begin{tabular}[b]{@{}l@{}}K = 1\\HF\end{tabular} & \begin{tabular}[b]{@{}l@{}}K = 1\\frontier\end{tabular} & \begin{tabular}[b]{@{}l@{}}K = 2\\HF\end{tabular} & \begin{tabular}[b]{@{}l@{}}K = 2\\frontier\end{tabular} & \begin{tabular}[b]{@{}l@{}}K = 4\\HF\end{tabular} & \begin{tabular}[b]{@{}l@{}}K = 4\\frontier\end{tabular} & \begin{tabular}[b]{@{}l@{}}K = 8\\HF\end{tabular} & \begin{tabular}[b]{@{}l@{}}K = 8\\frontier\end{tabular} \\
\midrule\noalign{}
\endhead
\bottomrule\noalign{}
\endlastfoot
d = 3.60 Å & 91.5 & 28.5 & 23.9 & 25.6 & 6.8 & 7.8 & 1.4 & 1.6 \\
d = 3.20 Å & 91.6 & 37.2 & 35.4 & 32.0 & 6.5 & 8.1 & 1.5 & 1.8 \\
d = 2.90 Å & 91.8 & 51.0 & 50.3 & 23.9 & 6.7 & 6.7 & 1.7 & 2.1 \\
d = 2.60 Å & 91.8 & 62.3 & 38.3 & 24.3 & 6.7 & 7.6 & 1.7 & 2.1 \\
d = 2.30 Å & 90.6 & 60.8 & 52.1 & 26.2 & 8.3 & 9.2 & 1.8 & 2.2 \\
λ = 0.2 & 91.7 & 62.9 & 39.5 & 36.4 & 7.7 & 8.1 & 2.0 & 2.2 \\
λ = 0.4 & 92.4 & 61.7 & 41.2 & 28.0 & 7.8 & 9.0 & 2.2 & 2.3 \\
λ = 0.6 & 94.0 & 53.5 & 50.0 & 33.8 & 9.8 & 10.6 & 2.3 & 2.5 \\
λ = 0.8 & 106.3 & 45.5 & 41.0 & 38.8 & 12.1 & 11.6 & 2.5 & 2.4 \\
λ = 1.0 & 113.4 & 31.6 & 28.2 & 26.2 & 11.4 & 10.5 & 2.5 & 2.5 \\
\end{longtable}}

{\scriptsize\setlength{\tabcolsep}{2.2pt}\begin{longtable}[]{@{}lllllllll@{}}
\caption{Median SKQD error (mEh) at all ten points with 8000 shots in total, divided equally among the K states, 20 seeds. At K = 8 the values equal those of Table B2.}\tabularnewline
\toprule\noalign{}
\begin{tabular}[b]{@{}l@{}}Point\end{tabular} & \begin{tabular}[b]{@{}l@{}}K = 1\\HF\end{tabular} & \begin{tabular}[b]{@{}l@{}}K = 1\\frontier\end{tabular} & \begin{tabular}[b]{@{}l@{}}K = 2\\HF\end{tabular} & \begin{tabular}[b]{@{}l@{}}K = 2\\frontier\end{tabular} & \begin{tabular}[b]{@{}l@{}}K = 4\\HF\end{tabular} & \begin{tabular}[b]{@{}l@{}}K = 4\\frontier\end{tabular} & \begin{tabular}[b]{@{}l@{}}K = 8\\HF\end{tabular} & \begin{tabular}[b]{@{}l@{}}K = 8\\frontier\end{tabular} \\
\midrule\noalign{}
\endfirsthead
\toprule\noalign{}
\begin{tabular}[b]{@{}l@{}}Point\end{tabular} & \begin{tabular}[b]{@{}l@{}}K = 1\\HF\end{tabular} & \begin{tabular}[b]{@{}l@{}}K = 1\\frontier\end{tabular} & \begin{tabular}[b]{@{}l@{}}K = 2\\HF\end{tabular} & \begin{tabular}[b]{@{}l@{}}K = 2\\frontier\end{tabular} & \begin{tabular}[b]{@{}l@{}}K = 4\\HF\end{tabular} & \begin{tabular}[b]{@{}l@{}}K = 4\\frontier\end{tabular} & \begin{tabular}[b]{@{}l@{}}K = 8\\HF\end{tabular} & \begin{tabular}[b]{@{}l@{}}K = 8\\frontier\end{tabular} \\
\midrule\noalign{}
\endhead
\bottomrule\noalign{}
\endlastfoot
d = 3.60 Å & 91.5 & 28.5 & 13.1 & 17.1 & 5.4 & 6.2 & 1.4 & 1.6 \\
d = 3.20 Å & 91.6 & 37.2 & 12.3 & 12.6 & 5.0 & 5.1 & 1.5 & 1.8 \\
d = 2.90 Å & 91.8 & 51.0 & 12.2 & 13.8 & 4.8 & 4.3 & 1.7 & 2.1 \\
d = 2.60 Å & 91.8 & 62.2 & 12.8 & 11.6 & 4.9 & 5.0 & 1.7 & 2.1 \\
d = 2.30 Å & 90.6 & 60.4 & 15.8 & 15.5 & 5.6 & 6.2 & 1.8 & 2.2 \\
λ = 0.2 & 91.7 & 62.7 & 20.1 & 17.3 & 5.5 & 5.6 & 2.0 & 2.2 \\
λ = 0.4 & 92.4 & 61.4 & 17.5 & 17.8 & 5.7 & 6.0 & 2.2 & 2.3 \\
λ = 0.6 & 94.0 & 53.1 & 20.0 & 19.6 & 6.2 & 7.4 & 2.3 & 2.5 \\
λ = 0.8 & 106.3 & 44.6 & 22.4 & 22.7 & 6.8 & 7.1 & 2.5 & 2.4 \\
λ = 1.0 & 113.4 & 31.4 & 19.6 & 16.4 & 6.9 & 6.6 & 2.5 & 2.5 \\
\end{longtable}}

\section*{Conflicts of interest}
D. Ahn is a co-founder of Singularity Quantum Inc.~and holds an equity interest in the company. There are no other conflicts to declare.

\section*{Data availability}
Geometries, active-space Hamiltonians (h\textsubscript{1}, h\textsubscript{2} and core energy for every point), the transpiled circuits, the raw hardware counts and probabilities, and all scripts are available at Figshare at \url{https://doi.org/10.6084/m9.figshare.34949209} (private link for review: \url{https://figshare.com/s/1d47022bd3f7b1431cd8}; the record will be made public on publication), together with the frozen-core energies, the random seeds of every simulation and recovery run, the circuit and software versions (PySCF 2.14.0, Qiskit 2.6.1, qiskit-addon-sqd 0.14.0, qiskit-ibm-runtime 0.51.0) and step-by-step instructions to reproduce each table and figure. The IBM jobs are \path{dbmun2e74qds73dt0thg} (test) and \path{dbmunal8ft8s738viis0} (main run) on ibm\_cleveland, \path{dbnl51oou4as73b4oqgg} (test) and \path{dbnl5hoou4as73b4or20} (identity control), and \path{dbo6nroou4as73b5jg9g} (K = 2). The IonQ jobs on Forte are \path{01a1b160-c795-7011-a578-19e0fd7c09f1}, \path{01a1b160-cab1-763e-9fcc-f698a11fa414}, \path{01a1b160-cd5a-728b-bb2b-6ebc361dd7e8} and \path{01a1b160-cfaa-708c-a6d7-1553a72eee74}, and \path{01a1bb9a-6971-71b8-8902-80320857017b} and \path{01a1bb9a-6c25-70ff-91e3-33a9395c99ca} for the identity control. The classical cost of the frontier state is the diagonalization of a 36-dimensional window Hamiltonian per geometry, and that of the reference energies is one CAS(12e,12o) FCI calculation (853,776 determinants) per geometry.
\begin{acknowledgement}
This work was supported by Korea National Research Foundation (NRF) grant No.~NRF-RS-2026-25612745, ICT R\&D program of IITP-2023-2021-0-01810, RS-2023-00225385, AFOSR grant FA2386-22-1-4052. The work was partly supported by the Cleveland Clinic Quantum Start-up Catalyzer Program and Amazon Web Services. The author acknowledges the use of IBM Quantum services for this work through the Cleveland Clinic's Quantum Start-up Catalyzer Program. The views expressed are those of the author, and do not reflect the official policy or position of IBM or the IBM Quantum team. This work was also supported by the National Quantum Laboratory at Maryland (QLab). The author acknowledges QLab for providing quantum computing resources on IonQ devices for this work. The views expressed are those of the author, and do not reflect the official policy or position of IonQ.

The author used Claude (Anthropic) for code development, numerical calculations and drafting of the manuscript, and Codex (OpenAI) for independent verification of the results. The author reviewed all results and text and takes full responsibility for the content.
\end{acknowledgement}

\bibliography{refs}
\end{document}